\documentclass[reprint, nofootinbib, amsmath, amssymb, aps, prd
]{revtex4-2}
\usepackage[utf8]{inputenc}
\usepackage{graphicx}
\usepackage{dcolumn}
\usepackage{xcolor}
\usepackage{bm}
\usepackage{hyperref}
\usepackage{orcidlink}
\usepackage{acronym}
\usepackage{xspace}

\newcommand{\msun}{\ensuremath{M_\odot}}
\newcommand{\cheff}{\ensuremath{\chi_\mathrm{eff} }\xspace}

\newcommand{\dd}{\mathrm{d}}

\begin{document}

\title{A three-dimensional atlas of the binary black hole population after GWTC-5}

\author{Thomas Dent\orcidlink{0000-0003-1354-7809}\textsuperscript{1}}
\thanks{Corresponding email: thomas.dent@usc.es}
\author{Jam Sadiq\orcidlink{0000-0001-5931-3624}\textsuperscript{2}}\thanks{Corresponding email: jsadiq@ifae.es}
\author{Ana Lorenzo-Medina\orcidlink{0009-0006-0860-5700}\textsuperscript{1}}
\author{Juan Calder{\' o}n Bustillo \orcidlink{0000-0002-4171-5884}\textsuperscript{1,3}}
\author{Andrew Lundgren \orcidlink{0000-0002-0363-4469}\textsuperscript{2,4}}

\affiliation{\textsuperscript{1} IGFAE, University of Santiago de Compostela, E-15782 Spain}
\affiliation{\textsuperscript{2} Institut de F{\' i}sica d'Altes Energies (IFAE), The Barcelona Institute
of Science and Technology, UAB Campus, E-08193 Barcelona, Spain}
\affiliation{\textsuperscript{3} Department of Physics, The Chinese University of Hong Kong, Shatin, N.T., Hong Kong}
\affiliation{\textsuperscript{4} Instituci{\'o} Catalana de Recerca i Estudis Avan{\c{c}}ats, E-08010 Barcelona, Spain}
\date{December 16, 2026}

\begin{abstract}
    It is very likely that two or more distinct formation channels contribute to the merging binary black hole (BBH) population observed in gravitational waves (GWs).  Estimating the relative contributions and properties of each channel is challenging, due to high uncertainties and possible overlaps between channels in the observable parameter space. %
    We show a multi-dimensional BBH merger distribution deduced from GWTC-5 observations without restrictive model assumptions, to aid in disentangling such ``subpopulations'' and quantifying overall trends and correlations. 
    Population inference is fundamentally limited by 
    the detection count and uncertainties in binary properties: our adaptive KDE-based analysis provides intuitive control of the associated bias-variance tradeoff. 
    We provide a 3D ``treasure map'' 
    over binary masses and effective inspiral spin $\cheff$ for locating population elements with specific mass ratio or spin properties.  We find mass features broadly in agreement with many parameterized and weakly-modeled analyses, but also an emerging unequal-mass overdensity towards $(m_1, m_2) \simeq (30, 10)\,\msun$.  BBH within the $\sim\!10\,\msun$ global maximum feature show apparent correlations between primary mass, mass ratio $q$ and \cheff.  The overall \cheff distribution has a sub-dominant positive component in addition to a near-Gaussian bulk centered close to $0$. 
    The spin distribution is consistent with isotropic tilts, except in the $\sim\!10\,\msun$ peak which prefers orbital alignment. 
    We find significant variations in the width of the \cheff distribution over component masses, consistent with a nontrivial contribution from hierarchical mergers. 
    We also provide sets of reweighted parameter samples derived from the inferred population distribution. 
\end{abstract}

\maketitle

\section{Introduction}

In the observing runs following the first detection of gravitational waves (GWs) from a binary black hole (BBH) merger~\cite{LIGOScientific:2016aoc}, the LIGO-Virgo-KAGRA (LVK) collaboration has produced catalogs of compact binary coalescences~\cite{LIGOScientific:2016dsl, LIGOScientific:2018mvr, LIGOScientific:2020ibl, LIGOScientific:2021usb, KAGRA:2021vkt, LIGOScientific:2025slb, LIGOScientific:2026wfs} recorded by an increasingly sensitive detector network~\cite{LIGOScientific:2014pky,VIRGO:2014yos,Capote:2024rmo,VIRGO:2026okv}. The recent cumulative release GWTC-5~\cite{LIGOScientific:2026sit} for data through the second part of the fourth observing run (O4b) contains 267 confidently identified compact-binary mergers suitable for population studies, the vast majority of them BBHs. With this growing sample size, the field has moved from characterizing individual events to inferring the astrophysical distribution of BBH masses, spins, and redshifts through hierarchical Bayesian inference \cite{LIGOScientific:2018jsj,LIGOScientific:2020kqk,KAGRA:2021duu,LIGOScientific:2025pop4,LIGOScientific:2026ctl}. 
The resulting population-level features (the global peak near $\sim\!10\,\msun$, a local maximum or change of slope near $\sim\!35\,$\msun, and the steepening of the secondary-mass distribution above $\sim\!40\,$\msun) are now measured with enough precision to pose challenges for possible explanations by BBH formation scenarios and models~\cite{LIGOScientific:2026ctl}. 

Among the observables accessible with GWs, black hole spins have long been considered as a feature able to discriminate between formation channels~\cite{Rodriguez:2016vmx, Mandel:2018hfr, Farr:2017uvj, Gerosa:2017kvu, Fishbach:2017dwv, Gerosa:2021mno, Callister:2021fpo, Franciolini:2022iaa, Biscoveanu:2026ikx}.
Isolated binary evolution through mass transfer or common-envelope phases tends to produce spins that are small and preferentially aligned with the orbital angular momentum~\cite{Kalogera:1999tq, Mandel:2018hfr}. Dynamical assembly in dense stellar environments instead produces isotropically oriented spins and hence a \cheff distribution symmetric about zero~\cite{Rodriguez:2016vmx}. Moreover, hierarchical mergers of second- and higher-generation black holes carry characteristic spin magnitudes $\chi\sim0.7$, with masses that can populate the pair-instability gap~\cite{Gerosa:2017kvu, Fishbach:2017dwv}. Population analyses of GWTC-5 already show this diversity. The LVK finds that most black holes are slowly spinning, but also identifies a subpopulation hosting a rapidly spinning ($\chi\sim0.7$) component, concentrated at primary masses of $\sim\!10$--$20\,$\msun and above $\sim\!45\,$\msun~\cite{LIGOScientific:2026ctl}. It further finds that the \cheff distribution is asymmetric, implying that at least $9\%$ of mergers arise in channels with some preference for spin-orbit alignment, and that the distribution broadens toward unequal mass ratios and higher redshift~\cite{Biscoveanu:2022qac,LIGOScientific:2026ctl}.

The value $\cheff=0$ is special under the spin isotropy expected for dynamical formation in stellar clusters; thus, if this channel contributes to detected events, as argued in many works, a symmetric zero-mean spin sub-population is expected.  Conversely, a positive mean \cheff is expected for the isolated binary channel.  

Recent work indicates that spins are not distributed independently of mass. Instead, the population may be organized into mass-dependent subpopulations with distinct spin and mass-ratio properties, or it may exhibit nontrivial dependence of these properties (evolution) over primary mass.  Using GWTC-4.0, several groups found evidence for sharp transitions in spin and pairing behavior with primary mass~\cite{Banagiri:2025dmy, Sridhar:2025kvi, Ray:2026uur, Hussain:2026pfm, Padhyegurjar:2026scg}. They also found a high-mass subpopulation consistent with hierarchical mergers in star clusters~\cite{Antonini:2024het, Plunkett:2026pxt, Berti:2025usa}. With GWTC-5, flexible Gaussian-process models identify transitions near $\sim15$, $35$, and $45\,\msun$ in both the mass-ratio and \cheff distributions~\cite{Flanagan:2026ayy, Flanagan:2026btu}. Further structure in \cheff beyond a single Gaussian bulk has also been reported~\cite{Alvarez-Lopez:2026ymo,Mould:2026hfh,Rinaldi:2026nyb}. 

Many of these conclusions, however, depend on the assumed functional form of the population model. 
Strongly parametrized models can yield misleading inferences, including inaccurate estimates of some population properties and spuriously significant correlations, when misspecified~\cite{Heinzel:2024hva}; i.e.\ if the assumed model distribution cannot accommodate the (unknown) true astrophysical one.  This drawback has motivated a growing family of weakly parametrized and non-parametric approaches, including B-spline and autoregressive models~\cite{Edelman:2022ydv, Callister:2023tgi, Godfrey:2023oxb}, binned Gaussian processes~\cite{Ray:2023upk, Sridhar:2025kvi}, Dirichlet-process mixtures~\cite{Rinaldi:2026nyb}, and PixelPop, which infers the merger rate on a dense multidimensional grid with a smoothing prior~\cite{Heinzel:2024jlc, Heinzel:2024hva,Alvarez-Lopez:2025ltt}. PixelPop and binned Gaussian processes were adopted directly in the LVK GWTC-5 population analysis~\cite{LIGOScientific:2026ctl}. Nonetheless, robustly measuring the full joint mass--spin distribution without imposing a parametric structure remains an open challenge, and is the focus of this work.

In this work, we use the iterative kernel density estimation (KDE) framework~\cite{Sadiq:2021fin, Sadiq:2023zee, Sadiq:2025vly} to study correlations between the masses and spins of BBHs observed in GWs, without assuming a parametric form for their joint distribution. The method reconstructs the population density directly from the observed events, so correlations and subpopulations can emerge from the data rather than being imposed by the model. The rest of this paper is organized as follows. In Sec.~\ref{sec:methods} we describe the GWTC-5 BBH data, our proposed iterative KDE method, the selection effects used in our analysis, and how we correct for biases in our method to improve its estimates. In Sections~\ref{sec:results} and \ref{sec:pop_PE}, we present the inferred joint mass-spin distribution, focusing on the correlations and subpopulations identified by our method. In Sec.~\ref{sec:discussion} we discuss the astrophysical implications of these features for BBH formation channels, and compare our results with those obtained using other proposed approaches in the literature.

\section{Methods and data}
\label{sec:methods}
\subsection{Data selection}
Our analysis uses BBH events from the GWTC-5.0 catalog with a false alarm rate (FAR) below the threshold of 1\,yr$^{-1}$~\cite{LIGOScientific:2025slb, LIGOScientific:2025snk, KAGRA:2023pio, LIGOScientific:2019lzm}, yielding 69 events from the first three observing runs (O1-O3), an additional 86 from the first part of the fourth observing run (O4a), and an
additional 104 from the second part of the fourth observing run (O4b) for a total of 259 BBH. 

\paragraph*{Parameter estimation} 
To represent the properties of the detected BBH and their uncertainties, we generally use ``Mixed'' samples from the GWTC-2.1, GWTC-3, GWTC-4.1 and GWTC-5 releases (whose candidates are included in the cumulative GWTC-5); these samples combine two waveform models to reflect possible systematic errors.  However, for GWTC-2.1 candidates, due to the incomplete coverage of the \textsc{SEOBNRv4PHM} model, the presence of many repeated, i.e.\ non-independent, samples for this model -- which obstructs their use in our bootstrap uncertainty estimation -- and a recently uncovered bug affecting the masses and \cheff values for several events~\cite{Manning:2026xxp}, we use only \textsc{IMRPhenomXPHM} samples.  For candidates added in the GWTC-3 release, we also remove any samples with duplicated \cheff and redshifted mass values (due to multinomial resampling),\footnote{We thank Michael Williams and Colm Talbot for clarifying the resampling process, for which see also~\cite{Ashton:2025xba}.} affecting at most a few percent of samples; for each candidate we thus obtain $\sim\!975$--$1000$ independent samples.  We further discuss sampling of parameter uncertainties in our population analysis below in Section~\ref{ss:pe_sampling}.

\subsection{Overview of iterative KDE reconstruction}

In \cite{Sadiq:2021fin} we proposed adaptive KDE as a non-parametric method to estimate population properties of BBH from observed GW data. KDE turns a set of sample points into a smooth, normalized probability density, with the smoothing adapting to local data density and tuned by cross-validation. We also apply iterative reweighting of samples, as demonstrated in \cite{Sadiq:2023zee}, to reduce the uncertainty in the properties of individual events by leveraging information from the population of detected events. Using this method, we have studied correlations between binary masses, and between mass and spin \cite{Sadiq:2025vly}, with GWTC-3 data, and have also examined the cosmological implications \cite{Sadiq:2025aog}.

At its core, the method estimates the population density as a sum of Gaussian kernels centered on the events,
\begin{equation}
\label{eq:basicKDE}
    \hat{f}(\mathbf{x}) = \frac{1}{N}
\sum_{i=1}^{N}
\frac{1}{\lambda_i}
\mathcal{N}\!\left(
\mathbf{x};
\mathbf{X}_i,
\lambda_i^2 \boldsymbol{\Sigma}
\right),
\end{equation}
where $\mathbf{x}$ is a vector of standardized event properties, $\boldsymbol{\Sigma}$ is a single global covariance matrix shared by all kernels, and $\lambda_i$ is a per-event adaptive bandwidth.  The adaptive bandwidth is set as $\lambda_i = \lambda(\hat{f}_0(\mathbf{X}_i)/g)^{-\alpha}$ using a pilot density $\hat{f}_0$ obtained using a fixed-bandwidth KDE, $\lambda$ being the global bandwidth used for the pilot KDE.  Due to the adaptive factor, kernels widen in sparse regions and sharpen where events cluster; here, $\alpha \in [0,1]$ controls the sensitivity to $\hat{f}_0$, while $g$ is a normalization factor ensuring that the geometric average of $\lambda_i$ is equal to $\lambda$.  In the analyses presented here we fix $\alpha$ to the inverse dimensionality of the space, as expected from simple scaling of the density of events, thus $\alpha=1/3$ for the space of $(m_1, m_2, \cheff)$ that we choose for reconstruction. 

In \cite{Sadiq:2025vly} we generalised this method by replacing the spherical kernel, $\boldsymbol{\Sigma} = h^2 \mathbb{I}$, with independent per-dimension bandwidths, $\boldsymbol{\Sigma}
= \operatorname{diag}\!\left( h_1^2,h_2^2,\ldots,h_d^2 \right)$ (while fixing $\lambda=1$), giving elliptical kernels while %
keeping the covariance matrix diagonal. Thus, the method never \emph{manufactures} correlations between parameters. %

\paragraph*{Treatment of biases and uncertainties} Three statistical challenges specific to gravitational-wave population inferences are addressed by our analysis. First, selection effects are accounted for through the sensitive volume--time \(VT\), which converts detected counts into an astrophysical rate,
\begin{equation}
\label{eq:ratedet}
  dN_{\mathrm{det}}(\mathbf{x}) = VT(\mathbf{x})\,d\mathcal{R}(\mathbf{x}).  
\end{equation}
Here, $\mathbf{x}$ represents the position within the mass-\cheff space: $VT(\mathbf{x})$ is then the sensitive volume-time for a source with specific intrinsic parameter values.  We estimate $VT(\mathbf{x})$ using a parameterized fit of the detection probability over masses, \cheff and luminosity distance~\cite{Lorenzo-Medina:2024opt,Sadiq:2025vly}, updated by also incorporating simulated signal (injection) analyses through the end of O4b~\cite{Essick:2025zed, lvk2026gwtc5o4absens, lvk2026gwtc5cumsens}. 

Our estimate of the rate density $\mathcal{R}(\mathbf{x})$ is thus a \emph{selection weighted} KDE: instead of assigning each kernel centered at $\mathbf{X}_i$ a weight of $1/N$ as in Eq.~\eqref{eq:basicKDE}, the weight is $W_{\text{sel},i} = VT(\mathbf{X}_i)^{-1}$, the overall normalization of the rate estimate thus being the sum of $VT(\mathbf{X}_i)$.  This procedure was shown to have acceptable accuracy within regions populated by detected events in \cite{Sadiq:2024xsz}. 

Second, finite-sample uncertainty is quantified through bootstrap resampling.  In a refinement of our previous treatments, we now apply a so-called ``Bayesian bootstrap''~\cite{Rubin:1981bootstrap} which applies a random, continuously distributed weighting to each event for each resample.\footnote{This name does not imply a Bayesian analysis; we note, though, that our chosen weight distribution $e^{-W_b}$ happens to be equal to the posterior PDF for a Poisson process parameter when 1 event is observed if the prior is chosen as $W_b^{-1}$.}  We achieve the correct mean and variance for a Poisson process by drawing the weights from an exponential distribution $p(W_b) = e^{-W_b}$ (see e.g.~\cite{repec:boc:csug22:10}).  The KDE event weights in a given resample are thus $W_{\text{sel},i} W_{b,i}$.  This procedure is intended to simulate both the expected statistical fluctuations in the relative density at different masses and spins, and in the total number of events detected.  

Care is needed in interpreting bootstrap uncertainties for regions of parameter space where only a few events, or only a single one, contribute significantly to the density.  The fractional rate uncertainty is of course high in such regions, and its estimate is not necessarily untrustworthy.  However, uncertainties in %
quantities related to event properties may be underestimated: for example 
the spin distribution conditioned on one or both masses.  Such quantities depend directly on the measured properties of detected events, but these are \emph{the same events for every bootstrap resample}.  We do not simulate the fact that a different realization of the astrophysical process would produce events with different masses and spins.  The presence of several events in a parameter region may be considered a proxy for such astrophysical uncertainty, but in sparsely populated regions this reasoning fails.  \emph{Thus, in regions with high rate uncertainty, the bootstrap procedure may underestimate the uncertainties of conditional event properties.}

Third, per-event measurement error is incorporated through a self-consistent \emph{iterative} procedure.  We select one posterior sample randomly for each event in each bootstrap estimate, but with unequal probability weights.  The weights are determined by a pre-existing rate estimate $\mathcal{R}(\mathbf{x})$, divided by the standard prior used for parameter estimation $\pi_\text{PE}(\mathbf{x})$.  The reweighted samples thus represent the uncertainty in event properties \emph{under the astrophysical prior corresponding to $\mathcal{R}(\mathbf{x})$}.  The rate estimate used here is the running median of a large number (typically $\sim\!10^3$) of previous iterations.  This iterative procedure builds a sequence of density estimates that converges or \emph{relaxes} towards a self-consistent joint estimate of both the population and the parameters of every event. 
We finally summarize uncertainties in the inferred population quoting medians and \(90\%\) confidence bands over order($10^3$) iterative bootstrap samples obtained after this relaxation has become stable, as discussed in more detail in the next subsection. 

The main strengths of the method are its speed, flexibility, and self-consistency. Its built-in limitations are that the smooth Gaussian kernel can over-smooth genuinely sharp or step-like features, while resolving high-dimensional ``local'' structure requires large event counts. In sparse regions, the estimate is dominated by a small number of kernels and consequently has very large uncertainties; in regions where detections are absent, the estimate tends to vanish and thus may be significantly biased.  The method may thus be described as ``asymptotic'', as estimates become increasingly trustworthy with higher detection counts.

\subsection{Event property uncertainties and stability of the reconstruction}
\label{ss:pe_sampling}

A technical limitation of any population analysis is the accuracy at which individual event properties are known. %
In common with other population analyses, we quantify these properties via previously produced posterior samples (e.g.\ \cite{lvk2026gwtc5perelease}), which were obtained assuming uninformative priors.  A single sample is drawn at each iteration using weights as described in the previous section. 
We monitor the \emph{effective number of samples} $N_{\rm eff}$ of every event for this drawing: with smaller $N_{\rm eff}$ values the parameter uncertainties are less faithfully represented.  For the majority of events, given $\sim\!1000$ initial PE samples, $N_{\rm eff}$ remains well above $100$ throughout the iteration process and asymptotes to a constant as the reconstructed population relaxes to a self-consistent state.\footnote{With a parameter space of higher dimensionality, correspondingly more effective samples would be required.}  For a minority of events, $N_{\rm eff}$ is order $100$ or less in some iterations.  We monitor the resulting sets of reweighted samples over many iterations to verify that parameter uncertainties remain adequately represented: we also use the evolution of the mean and minimum $N_{\rm eff}$ over events to monitor the relaxation (convergence) of the population distribution. 
See also Section~\ref{sec:pop_PE} for discussion of the resulting population-informed event properties.

In comparison to previous works, %
changes have been made to the algorithm to avoid instabilities arising from finite sampling that arose in some regions of parameter space.  Concretely, with the previous method, some events showed a bimodal parameter distribution, with one mode being radically \emph{under-sampled} -- having in some cases only order(1) PE sample.  The sampling then simply fails to represent the parameter uncertainty in the neighborhood of such ``isolated'' samples, and the resulting population reconstruction is not reliable.  The iterative method then also exhibits instabilities: the same isolated samples are repeatedly selected %
until they dominate the reweighting for some events and $N_{\rm eff}$ becomes of order $10$ or less. 

We restrict possible under-sampling by limiting the number of times any one sample can be repeated within the buffer representing the reconstructed rate density: concretely, we do not allow any sample to recur more than 10 times, which limits how far our reweighted parameter estimate can diverge from the original PE posterior.  Also, using the median rate estimate over the buffer, rather than the mean (as in~\cite{Sadiq:2025vly}) to perform reweighting is found to eliminate instabilities: heuristically, the median is insensitive to outliers.

\subsection{Bias-variance tradeoff in population reconstruction}
\label{ss:bias_variance}
BBH population models have (hyper)parameters controlling the scale(s) of \emph{variation} of the rate density over the source parameters.  Schematically, different ranges of values for $|\partial \ln \mathcal{R}/\partial \theta|$ are allowed or favored by the form of the model and its (hyper)priors.  For the KDE, these `variability parameters' are simply the kernel bandwidths in different dimensions, and at different points in parameter space if using adaptive bandwidth.  In general, one has the choice to fix such parameters by hand; or fit them to optimize some figure of merit; or to perform inference, i.e.\ derive a likelihood and a posterior for them.  

With a finite event sample one cannot measure arbitrarily `rapid' variations with useful precision.  Models with arbitrarily rapid changes in rate over source parameters, e.g.\ arbitrarily narrow peaks, also present technical challenges for valid inference, since resampling of event parameters will run into a high variance regime.  Thus, there is a limit of flexibility or rapid variation beyond which the population estimate is effectively uninformative. 

In the opposite limit, rate reconstructions constrained to vary slowly over parameter space -- which we call inflexible or `stiff' -- can exhibit high precision, since many events effectively contribute to the estimate at a given point, but may be significantly biased if the true rate density varies more rapidly. 

Rate density \emph{uncertainty estimates}, obtained either via Bayes\-ian inference or classical techniques such as bootstrapping, are a crucial tool for resolving this tradeoff.  Two simple observations will guide us.  First, if the estimated rate variation between two points in parameter space $\mathbf{x}_1$, $\mathbf{x}_2$ is within the (say, 90\%) uncertainty at both points, we do not expect to obtain a more accurate estimate of the difference by increasing model flexibility to allow more rapid variation.  Second, if we have two estimates, derived from a more flexible and a less flexible (`stiffer') model, the stiffer estimate is significantly biased
\emph{if} it lies outside the uncertainty region of the more flexible one. 

These points suggest a strategy of starting with a `stiff' (slowly-varying) and presumably biased model, then progressively increasing model flexibility until reaching a regime where different estimates do not show inconsistency, within uncertainties.  Specifically, if we are interested in measuring the difference between $\mathcal{R}(\mathbf{x}_1)$ and $\mathcal{R}(\mathbf{x}_2)$, we expect a precise but biased (under)estimate from a too-stiff model, and an accurate but high-variance (imprecise) measurement from a too-flexible one.  If an `optimal' measurement exists, minimizing the expected combined error from bias and variance, it should be consistent with more flexible models within their uncertainties, but may not be consistent with stiffer ones. 

For the KDE method, these considerations imply that a suitable choice of bandwidth can be informed by performing several analyses with different bandwidths, and comparing the resulting estimates and bootstrapped uncertainties (keeping in mind the limitations of the bootstrap in sparsely populated regions).  For most of the analyses presented here concerning the 2D mass distribution or overall \cheff distribution, we use bandwidths $h = (0.15, 0.15, 0.2)$ over the standardized parameter space corresponding to $(m_1, m_2, \cheff)$; however, when studying the detailed dependence of spin properties on masses we use $h = (0.2, 0.2, 0.2)$ in order to better control uncertainties (see Sec.~\ref{subsec:results_spin} for details).

\section{Results: the BBH landscape}
\label{sec:results}

The outputs of our 3D analysis consist of the sets of weighted parameter samples (one per event) at each of order(1000) bootstrap iterations, and the corresponding weighted adaptive KDE which reconstructs the astrophysical rate density.  These results can be summarized and visualized in several different ways in order to obtain insights about the structure of the BBH population, and to compare with results from other analyses---which in most cases use models that either consider fewer dimensions, or impose restrictive functional forms. 

We begin with the population distribution over component masses, updating estimates first presented in \cite{Sadiq:2023zee}.  We then investigate the population spin dependence by considering the global distribution of \cheff; the joint distribution of effective spin with each component mass; and finally, the dependence of selected summary statistics over \cheff over the component mass plane.  Thus, beyond identifying possible subpopulations and correlations as in previous works, we are able to precisely locate such features, identifying which regions of mass and spin contribute most to our knowledge of the population. 

\subsection{Mass dependence}
\label{subsec:results_mass}

\begin{figure}[tbp]
    \includegraphics[width=\columnwidth]{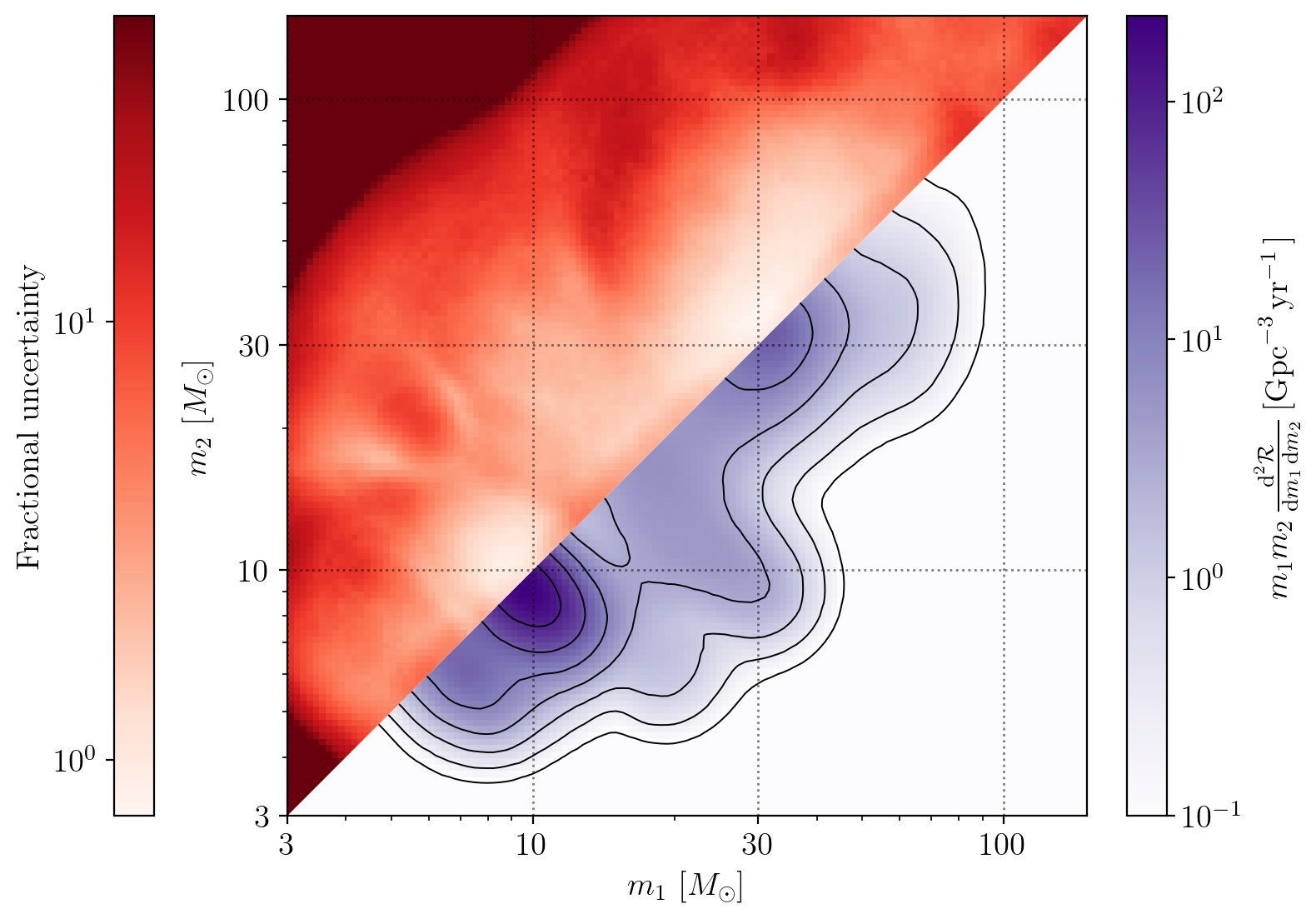}
    \caption{Rate density of BBH mergers over component masses from 3D KDE reconstruction using GWTC-5 data. 
    The median estimate over bootstrap iterations is shown in the bottom right triangle, with fractional uncertainty (symmetric 90\% interval) in the top left.}
    \label{fig:m1m2-2D-rate-unc}
\end{figure}

\begin{figure}[tbp]
    \centering
    \includegraphics[width=0.98\columnwidth]{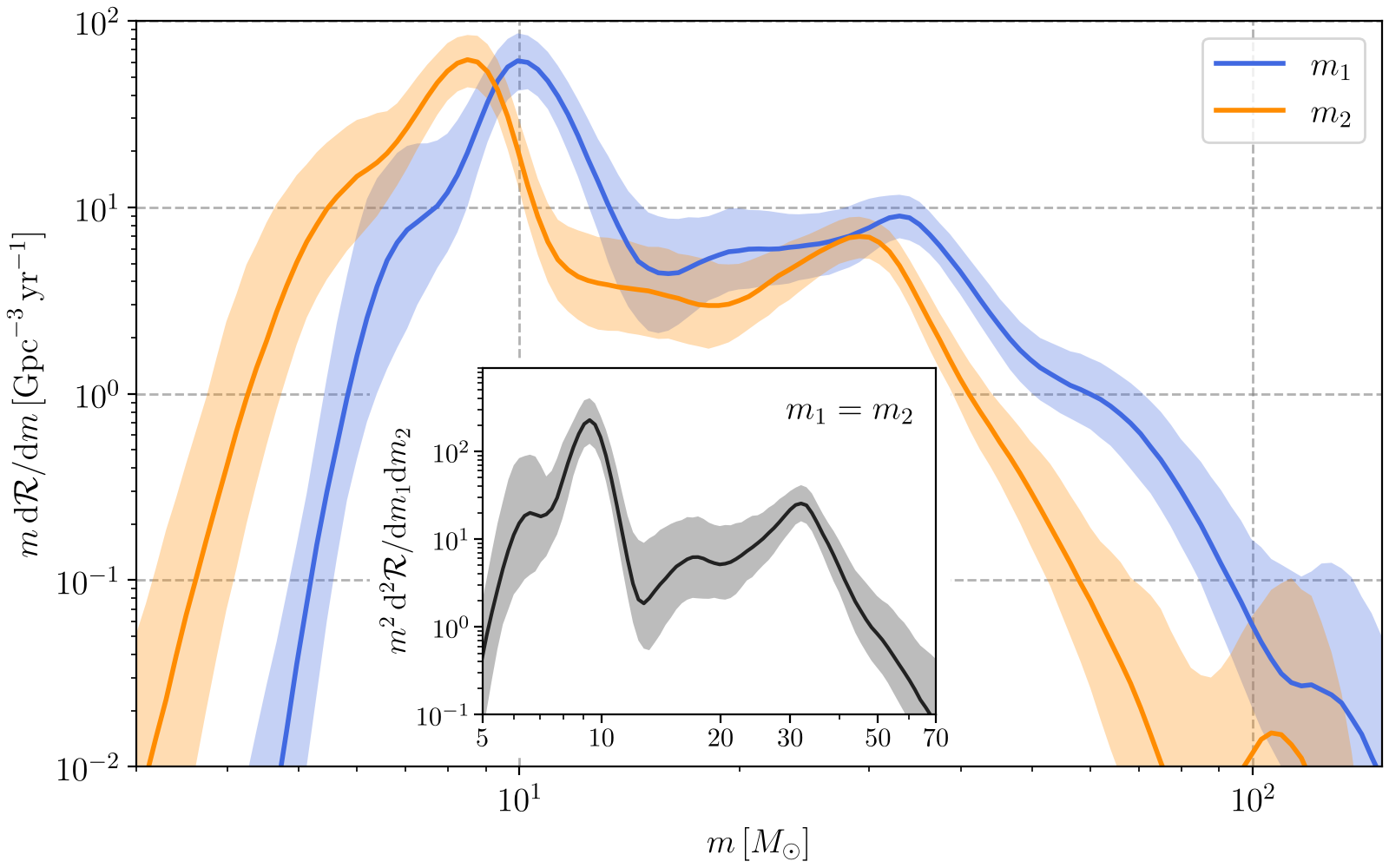}
    \caption{Rate density of BBH mergers over each component mass: %
    we show the median and 90\% symmetric uncertainty estimates from bootstrap iterations.
    }
    \label{fig:m1m2-1D-rates}
\end{figure}

We first describe the detailed structure of the population over component masses: these results are obtained by integrating the 3D rate estimates over \cheff, which may be performed computationally cheaply via a simple ``kernel trick'' without full evaluation on a 3D grid, as shown in Appendix~\ref{app:analytic}. 
The 2D mass distribution is shown in Fig.~\ref{fig:m1m2-2D-rate-unc}.
The corresponding marginal rates over each component mass, computed via one additional integral, are shown in Fig.~\ref{fig:m1m2-1D-rates}. 

The two-dimensional estimate is well-defined (with relatively small fractional uncertainty) over a broad region from primary mass slightly below $10\,\msun$ up to order $70\,\msun$, and for mass ratios $q \gtrsim 0.3$.  Beyond this, our estimate relies on a few events at or close to the edges of the distribution.  The features identifiable at $(m_1, m_2)\simeq 10\,\msun$ and $\simeq 30\,\msun$ within this region, which cover large fractions of the astrophysical BBH merger population or the \emph{detected} catalog, respectively, are known from many previous studies (see e.g.~\cite{Tiwari:2020otp,LIGOScientific:2025pop4, LIGOScientific:2026ctl}). 
Examining the joint dependence on both masses reveals aspects which were less evident from 1D and/or restricted parameterized model studies. 

In order to identify structure in the joint mass distribution, we search 
for the local maxima and minima of the %
rate density $m_1 m_2\,\mathrm{d}^2\mathcal{R}/\mathrm{d}m_1\mathrm{d}m_2$ over a grid of component masses.\footnote{See~\cite{DeRenzis:2026hcp,Mancarella:2026yaa} for more detailed exploration of ``feature finding'' over the binary mass plane in the context of cosmography.} 
We choose to investigate the density over logarithmic mass space $(\ln m_1, \ln m_2)$ given the wide range of component masses and the prevalence of power-law behaviour in astrophysics; however, a similar set of features appears in the ``linear'' rate density $\mathrm{d}^2\mathcal{R}/\mathrm{d}m_1\mathrm{d}m_2$. 

The most prominent features all lie on the equal-mass line. (To quantify the uncertainty in these features from bootstrap iterations, for simplicity we consider only the density along $m_1 = m_2$.) The global 
maximum rate density lies at $m_1 = m_2 = 9.3^{+0.3}_{-0.5}\,\msun$ (median and symmetric $90\%$ interval) and a
second maximum, roughly an order of magnitude lower, appears in all iterations at
$m_1 = m_2 \simeq 32.0^{+2.1}_{-3.8}\,$\msun. 

Between them lies a local minimum at
$m_1 = m_2 = 12.8^{+7.8}_{-0.8}\,\msun$  %
where the 2D rate density falls by a factor of $\sim100$ relative to the $9\,\msun$ peak.  Along the equal-mass line this dip is 
present in every iteration.  For the median estimate it is a true two-dimensional minimum rather than a
saddle point between the two peaks, however this is only the case for 
$70\%$ of iterations. 
(Increased 2D rate uncertainty due to a scarcity of detected mergers is visible in Fig.~\ref{fig:m1m2-2D-rate-unc} around this minimum.) 
The existence of a gap between the $\sim\!10\,\msun$ feature and the higher-mass population, with specific signatures in the ($m_1$, $m_2$) plane~\cite{Tiwari:2025lit,Legred:2026oiz}, has been suggested as a possible outcome of stellar evolution and core collapse physics~\cite{Schneider:2023mxe,Disberg:2023gel, Galaudage:2024meo,Willcox:2025poh}, however the results here do not entirely support such a ``compactness peaks'' interpretation as the distribution above the gap is relatively featureless. 

While the individual component mass distributions shown in Fig.~\ref{fig:m1m2-1D-rates} are rather flat between the two maxima, the 2D rate reveals an apparently separate branch extending to mass ratio $\sim\! 3:1$ with a rapid fall-off beyond $(m_1, m_2)\simeq (30, 9)\,\msun$ (compare~\cite{LIGOScientific:2025pop4,Tiwari:2025oah,LIGOScientific:2026ctl}).  As the majority of events in such an unequal-mass ``horizontal'' branch~\cite{Guttman:2026cnv} were identified in O4b, and as such features are effectively invisible when plotting only one component mass, it previously received only limited discussion, though a corresponding chirp-mass feature was found in \citet{Tiwari:2023xff}. 

At high masses, both the primary and secondary distributions fall off rapidly (Fig.~\ref{fig:m1m2-1D-rates}); simply due to the condition $m_2 \leq m_1$, one expects a steeper decrease for $m_2$~\cite{Antonini:2026yzo,Roy:2026tce}.  However the primary spectrum also indicates a ``break'' (point of inflection) around $60\,\msun$, similar to features noted in~\cite{Wang:2025nhf,Pierra:2026ffj,Gennari:2026dfy,Mould:2026hfh}.  The 2D BBH distribution is then dominated at higher masses by more unequal-mass systems with $m_2$ in the $30\text{--}40\,\msun$ range.  Such behaviour has been suggested as a signature of hierarchical formation, with the primary being a possible ``second-generation'' BH, e.g.~\cite{Tong:2025wpz}, though see \cite{Ray:2025xti,Mould:2026sww} and \cite{Olejak:2026nhy} for alternative interpretations of the data and its astrophysical origins. 

\paragraph*{Secondary and mass ratio distributions}

\begin{figure}[tbp]
    \centering
    \includegraphics[width=0.75\linewidth]{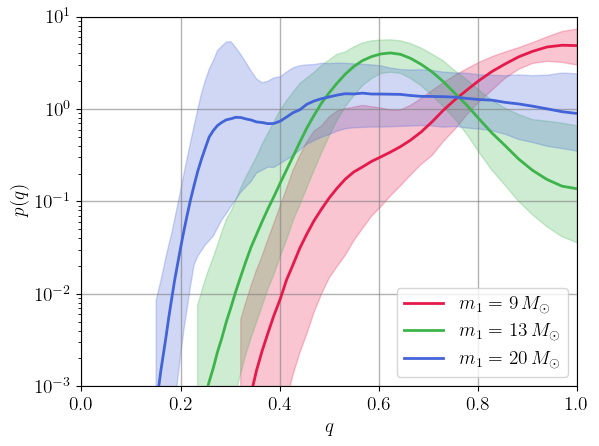}
    \includegraphics[width=0.75\linewidth]{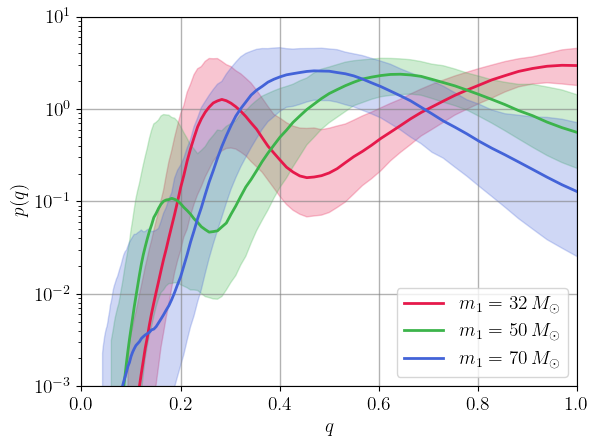}
    \caption{Distribution of mass ratio $q$ at fixed values of primary mass $m_1$. Top: low primary mass, $m_1 = (9, 13, 20)\,$\msun. Bottom: high primary mass, $m_1 = (32, 50, 70)\,$\msun.}
    \label{fig:mass-ratio-at-m1}
\end{figure}

Structures in the 2D mass distribution and their uncertainties may also be visualized by taking ``slices'' through the distribution at 
constant primary mass.  In Figure~\ref{fig:mass-ratio-at-m1} we show conditional $q$ distributions, highlighting $m_1$ values that characterize the 2D structure. 
A range of different behaviours is evident, notably a strong variation from the low-mass $9\,\msun$ global maximum dominated by $q\sim 1$ to the local minimum just above.  This variation implies that $m_1$ and $q$ are \emph{inversely correlated} within the low-mass peak: the 2D mass structure is more complex than is visible in 1D distributions, either over masses or over $q$.  While any connection of such structure to astrophysical formation must be speculative at present, it has been suggested, based on detailed modelling of isolated binaries undergoing stable mass transfer, that a similar inverse correlation could result from systems either undergoing or not undergoing mass ratio reversal \cite{Maclean:2026koa}; see~\cite{Broekgaarden:2022nst,Chen:2026kyj} for related work on mass ratio reversal, and \cite{Zevin:2022wrw,Gallegos-Garcia:2026vio} for more general discussion of mass ratios and low-mass isolated binary evolution. 

For $m_1\sim 32\,\msun$ we see both a broad peak around equal mass, and a significant $q\sim 0.3$ secondary branch.  For primaries above the $30\text{--}40\,\msun$ range, significantly unequal masses are preferred. 
\begin{figure}[tbp]
    \centering
    \includegraphics[width=0.8\linewidth]{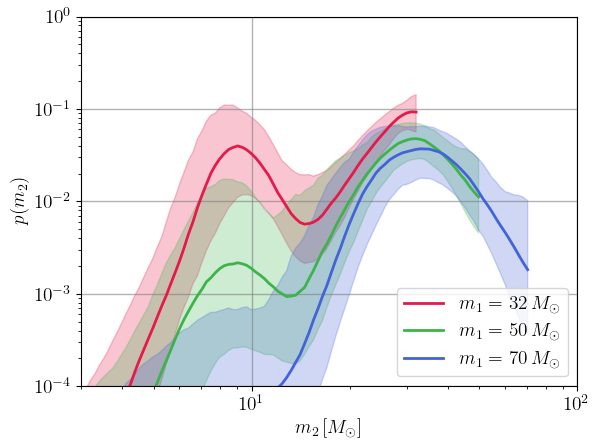}
    \caption{Distribution of secondary mass $m_2$ at fixed values of primary mass $m_1 = (32, 50, 70)\,$\msun. %
    }
    \label{fig:secondary-mass-at-m1}
\end{figure}
We highlight in Figure~\ref{fig:secondary-mass-at-m1} how features in the secondary distribution are \textit{stable} over primary mass above this range: higher-mass black holes preferentially merge with secondaries of $30\text{--}35\,\msun$ (as found already in GWTC-3~\cite{Sadiq:2023zee}), and more rarely with $\sim\!9\,\msun$ secondaries.  Such a ``persistence'' of features in $m_2$ has been noted as a possible signature of dynamical formation, being the imprint of an underlying single BH mass distribution~\cite{Fishbach:2019bbm,Farah:2023swu,Antonini:2026yzo} on stochastically paired binaries under the constraint $m_2 \leq m_1$, though the low-mass ($< 15\,\msun$) part of the population is not consistent with this scenario~\cite{Antonini:2026yzo}.

\subsection{Effective spin dependence and mass-spin correlations}
\label{subsec:results_spin}

We now broaden our view to the full 3D reconstruction; here we immediately face the question of displaying the features of such a distribution (and their uncertainties). 
\begin{figure}
    \centering
    \includegraphics[width=0.9\columnwidth]{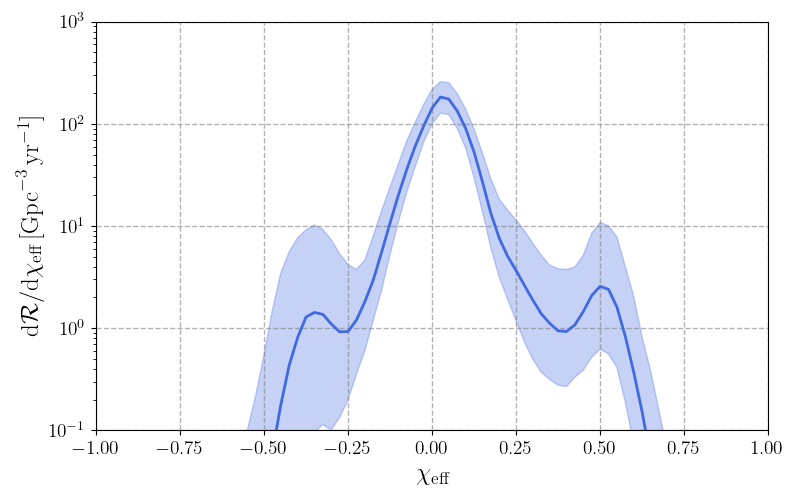}
    \caption{Merger rate density over \cheff for the BBH population, marginalizing our 3D estimate over both component masses.}
    \label{fig:cheff-1Drate}
\end{figure}
As the global rate as a function of \cheff has been addressed in several studies (notably~\cite{Miller:2020zox,Roulet:2021hcu,Golomb:2022bon,Callister:2022qwb,Fishbach:2022lzq,LIGOScientific:2026ctl,Alvarez-Lopez:2026ymo,Mould:2026hfh}), for simplicity we first consider its 1d distribution -- shown in Fig.~\ref{fig:cheff-1Drate} -- though this may be difficult to interpret in the presence of multiple channels and/or correlations. 
The distribution is well measured only between approximately $(-0.25, 0.6)$ in \cheff, due to low statistics at the extremes.  Overall, rather than a skew-Gaussian or similar form (as discussed in~\cite{Banagiri:2025dxo,LIGOScientific:2025pop4,LIGOScientific:2026ctl}) we find an apparent superposition of different distributions. The bulk appears consistent with a symmetric near-Gaussian distribution centered at slightly positive \cheff, but a significant excess appears on the positive side extending from $\cheff \sim 0.2$ up to $\sim\!0.5$~\cite{Alvarez-Lopez:2026ymo,Mould:2026hfh}, along with a much less significant excess over negative values.  
\begin{figure*}[tbp]
    \centering
    \includegraphics[width=0.95\columnwidth]{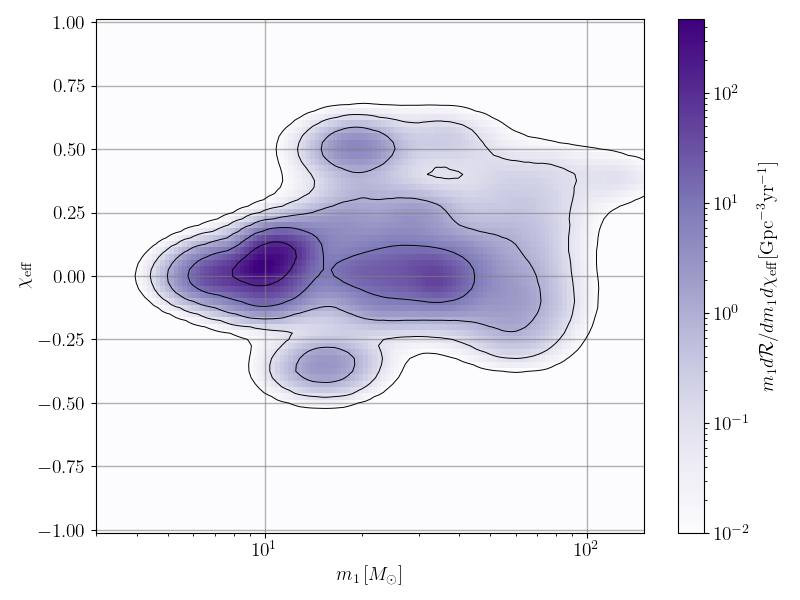}
    \hspace{0.3cm}
    \includegraphics[width=0.95\columnwidth]{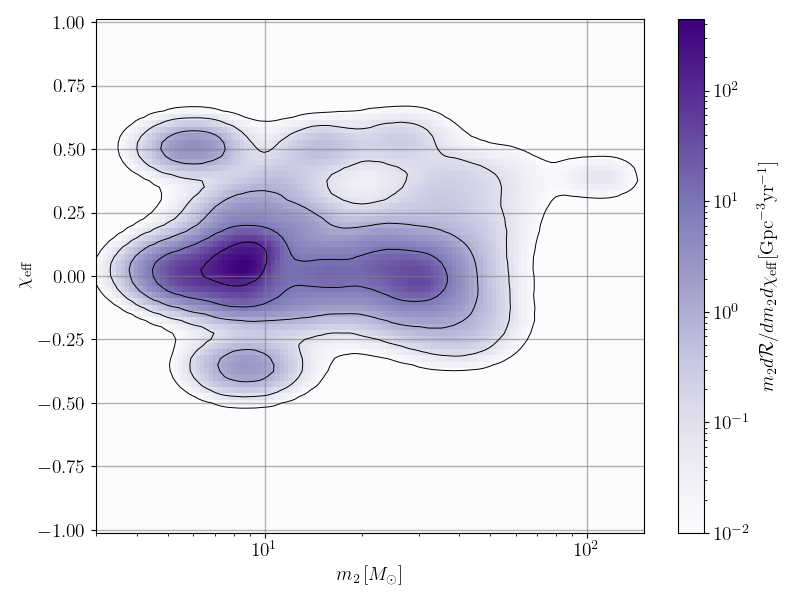}
    \caption{Merger rate median estimates over each component mass and \cheff, marginalizing our 3D rate estimate over the other component mass.
    Left: Rate over $(m_1, \cheff)$; right, rate over $(m_2, \cheff)$.}
    \label{fig:m-chieff-2D-rates}
\end{figure*}

We may ``unwrap'' this global 1d distribution into rate density of mergers over \cheff and primary or secondary mass, as in Fig.~\ref{fig:m-chieff-2D-rates}. 
\begin{figure*}[tbp]
    \centering
    \includegraphics[width=0.8\columnwidth]{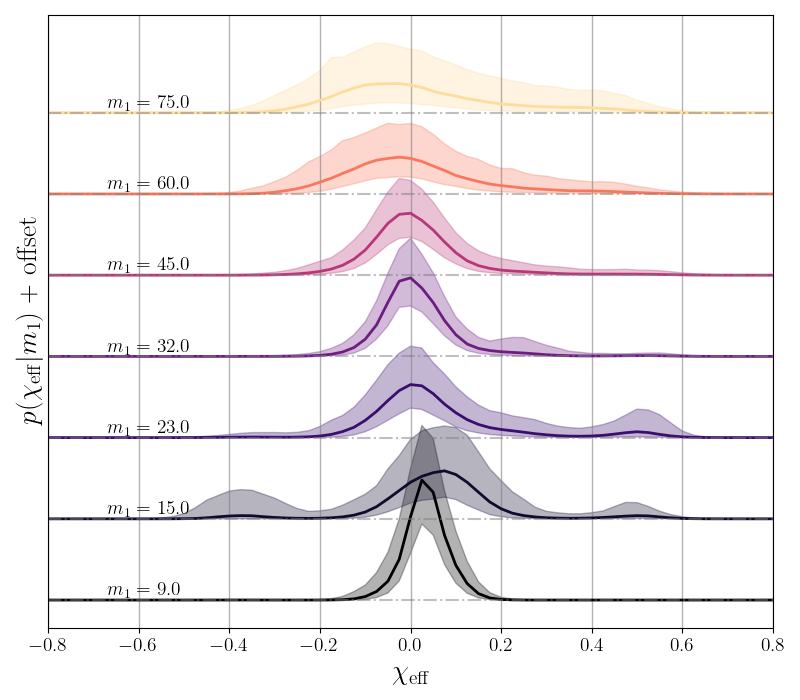}
    \hspace{1.2cm}
    \includegraphics[width=0.8\columnwidth]{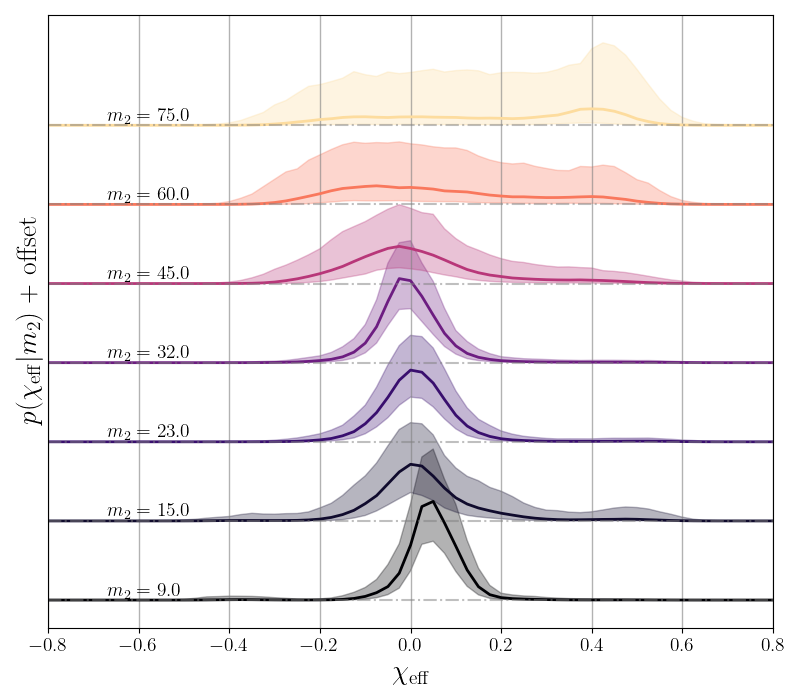}
    \caption{\cheff population probability distribution with uncertainties, at given constant component mass values: left, at constant $m_1$; right, at constant $m_2$.}
    \label{fig:p-chieff-mass-slices}
\end{figure*}
Uncertainties are indicated in Fig.~\ref{fig:p-chieff-mass-slices} for some chosen ``slices'' at constant component mass.\footnote{To control uncertainties at the cost of possibly over-smoothing mass dependence, in these and subsequent results we set the (standardized) kernel bandwidths to $0.2$ over both mass and spin dimensions.}
The bulk of the \cheff distribution is then mainly due to the $\sim\! 10\,\msun$ region, with some contribution from the $\sim\! 35\,\msun$ feature. 

We note a trend or correlation around $m_1\simeq 10\,\msun$: \emph{the mean of the \cheff distribution increases with $m_1$ in this region}.  We find this to be statistically significant as the mean \cheff at $m_1=7\,\msun$ is consistent with zero, while for instance at $m_1=13\,\msun$ it is confidently positive, although small ($\sim\!0.05$). 
Care is needed to interpret this feature, as there is a well known measurement degeneracy affecting the binary mass ratio -- and hence $m_1$ -- and the aligned spin~\cite{Baird:2012cu,Ng:2018neg}.  In general, for low-mass BBH the chirp mass $\mathcal{M}$ is measured more accurately than any other property; 
considering the parameter samples selected in our analysis we find that the correlation persists between \cheff and $\mathcal{M}$, %
thus it is unlikely to be purely an artefact of parameter measurement degeneracy.  A followup with strongly-parameterized models may be useful to confirm any correlations within the low-mass peak. 

Passing to the $32\,\msun$ peak, the population bulk is nearly symmetric \emph{about zero}, with a small excess tail to positive values. 
For masses $\sim\!50\,\msun$ and above, the distribution broadens significantly.  However, we do not find values of $\cheff < -0.3$ are supported in this region; the low-mass ``island'' with more negative $\cheff$ is due to \emph{one single event}, GW241110 \cite{LIGOScientific:2025brd} and as discussed above, our bootstrap uncertainties are not reliable in the single-event regime.  Thus, we do not find clear indications of BBH with \emph{large negative} \cheff.  %
By contrast, a positive-\cheff excess is supported over a wide range of masses~\cite{Li:2025rhu,Flanagan:2026ayy,Flanagan:2026btu,Rinaldi:2026nyb}, including the $30$--$40\,\msun$ region, with support from several BBH events. 
The apparent dominance of positive \cheff at the largest masses plotted ($\sim\!100\,\msun$) is again a case of small number statistics, as only a handful of outlying events contribute. 

\begin{figure}
    \centering
    \includegraphics[width=0.49\columnwidth]{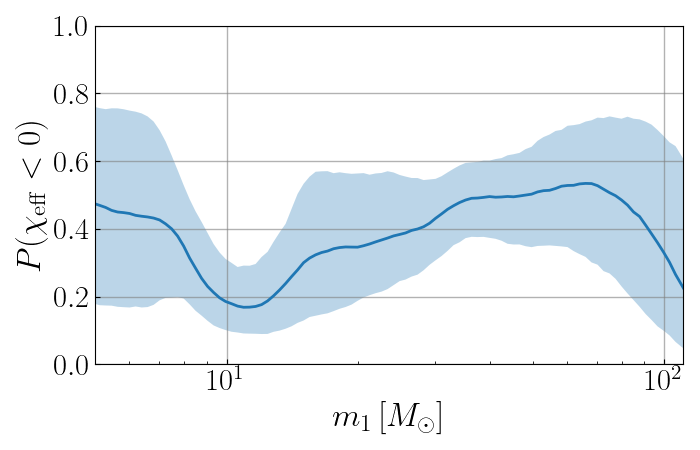}
    \includegraphics[width=0.49\columnwidth]{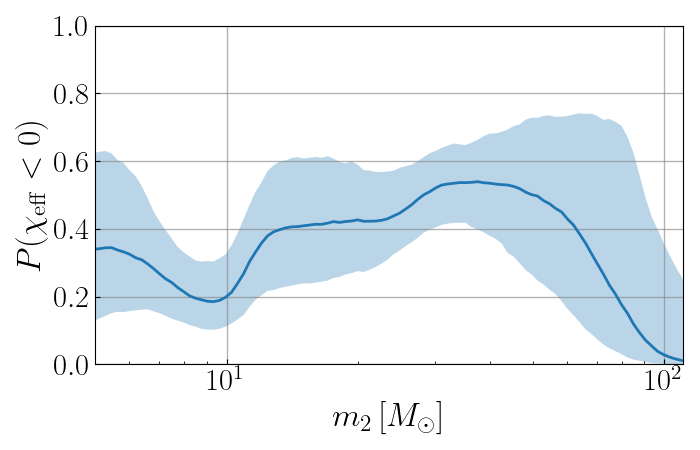}\\[2pt]
    \includegraphics[width=0.49\columnwidth]{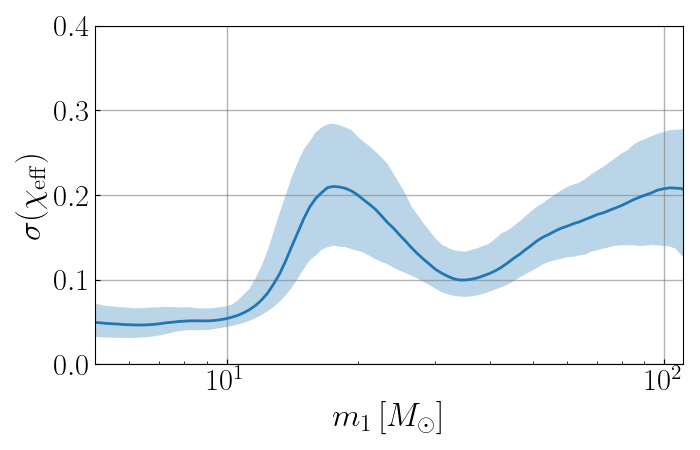}
    \includegraphics[width=0.49\columnwidth]{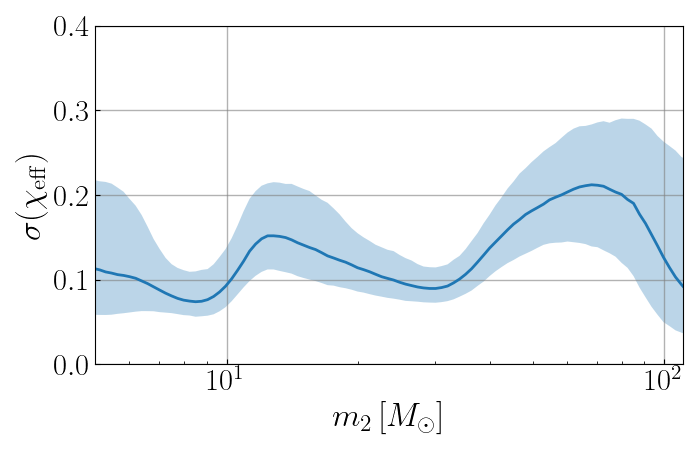}
    \caption{The fraction of negative-\cheff mergers (top) and the population standard deviation of \cheff (bottom),
    as functions of primary (left) or secondary mass (right). 
    }
    \label{fig:chieff_stats_m1}
\end{figure}

Rather than discrete slices of component mass, we also examine trends over mass for summary statistics of the \cheff distribution in Figure~\ref{fig:chieff_stats_m1}. 
We calculate the inferred fraction of mergers with negative \cheff, which is expected to be $0.5$ for classical stellar cluster dynamical formation, but may be significantly smaller for isolated binary or other channels where a preferred direction is present; we also estimate the standard deviation of the \cheff population distribution.  (In previous work we considered the distribution mean, however that measure is more influenced by small numbers of outlier events.)

The negative-\cheff fraction is then (barely) consistent with $0.5$ over most of the mass range except in the vicinity of $10\,\msun$, where it is $\sim\!0.2$, indicating a strong preference for positive spin-orbit alignment.\footnote{Estimates in the high component-mass limit are again dominated by one or two events, and thus may have underestimated uncertainties.} This reinforces the observation of \cite{Godfrey:2023oxb} that isolated-binary formation may dominate in the low-mass peak; depending on model details and assumptions, this pathway may also produce a nonzero negative-\cheff fraction~\cite{Baibhav:2024rkn} (cf.~\cite{Dossena:2026cwf}).  However, hierarchical triple evolution~\cite{Stegmann:2025zkb,Flanagan:2026btu,Stegmann:2026rvs} may also result in a small but positive mean $\cheff$ distribution. 

The \cheff standard deviation $\sigma_{\cheff}$ strikingly oscillates between small ($\leq\!0.1$) and larger ($\sim\!0.2$ or larger) values.  While the interpretation of this variation depends strongly on the (unknown and highly uncertain) natal spins of BH under various formation scenarios, a common interpretation of the ``broader'' values has been hierarchical mergers~\cite{Baibhav:2020xdf,Mapelli:2021syv,Baibhav:2021qzw,Antonini:2025zzw}.  Concretely, if natal spins are assumed small and a second generation of BBH mergers has mass ratios $q\simeq 0.5$ then the \cheff distribution is uniform and extends symmetrically to about $\pm 0.47$~\cite{Antonini:2025zzw}, implying a value $\sigma_{\cheff} \simeq 0.27$.  As noted earlier we do not find such large negative \cheff values, and our inferred \cheff distributions are not close to uniform except well above $50\,\msun$ (Fig.~\ref{fig:p-chieff-mass-slices}); due to both these factors, we find somewhat smaller $\sigma_{\cheff}$.  A lack of negative-\cheff BBH beyond $-0.3$ may still reflect small number statistics \cite{Fishbach:2022lzq} rather than being a fundamental population property; uncertainties remain large, and it is likely that the KDE has some bias in estimating $\sigma_{\cheff}$ from a relatively small number of events.  Broadly, a nontrivial fraction of BBH with components above $10\,\msun$ may be of hierarchical origin, but our results do not clearly show a regime dominated by such mergers. 

\begin{figure}
    \centering
    \includegraphics[width=0.9\columnwidth]{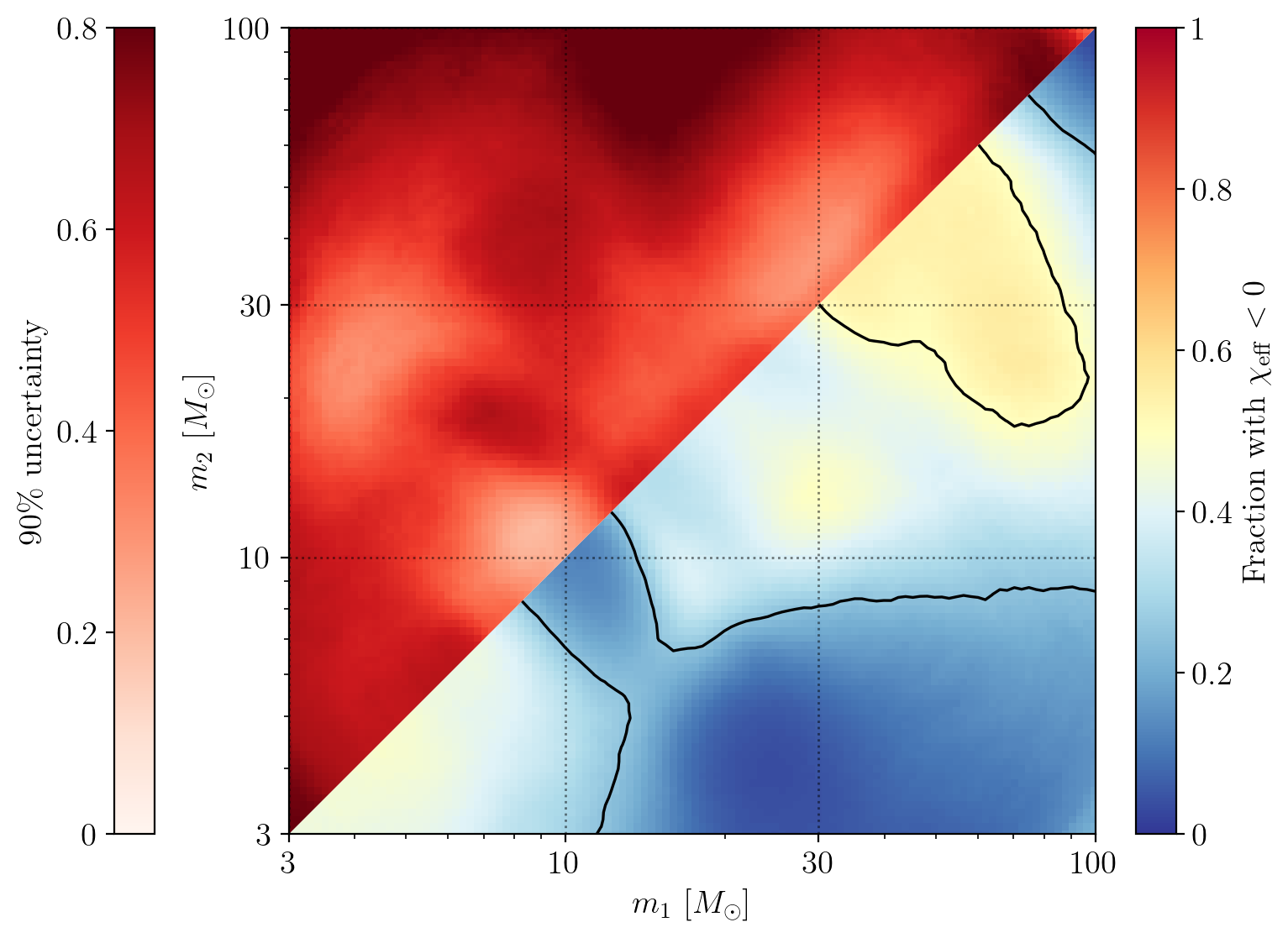} \\
    [2pt]
    \includegraphics[width=0.9\columnwidth]{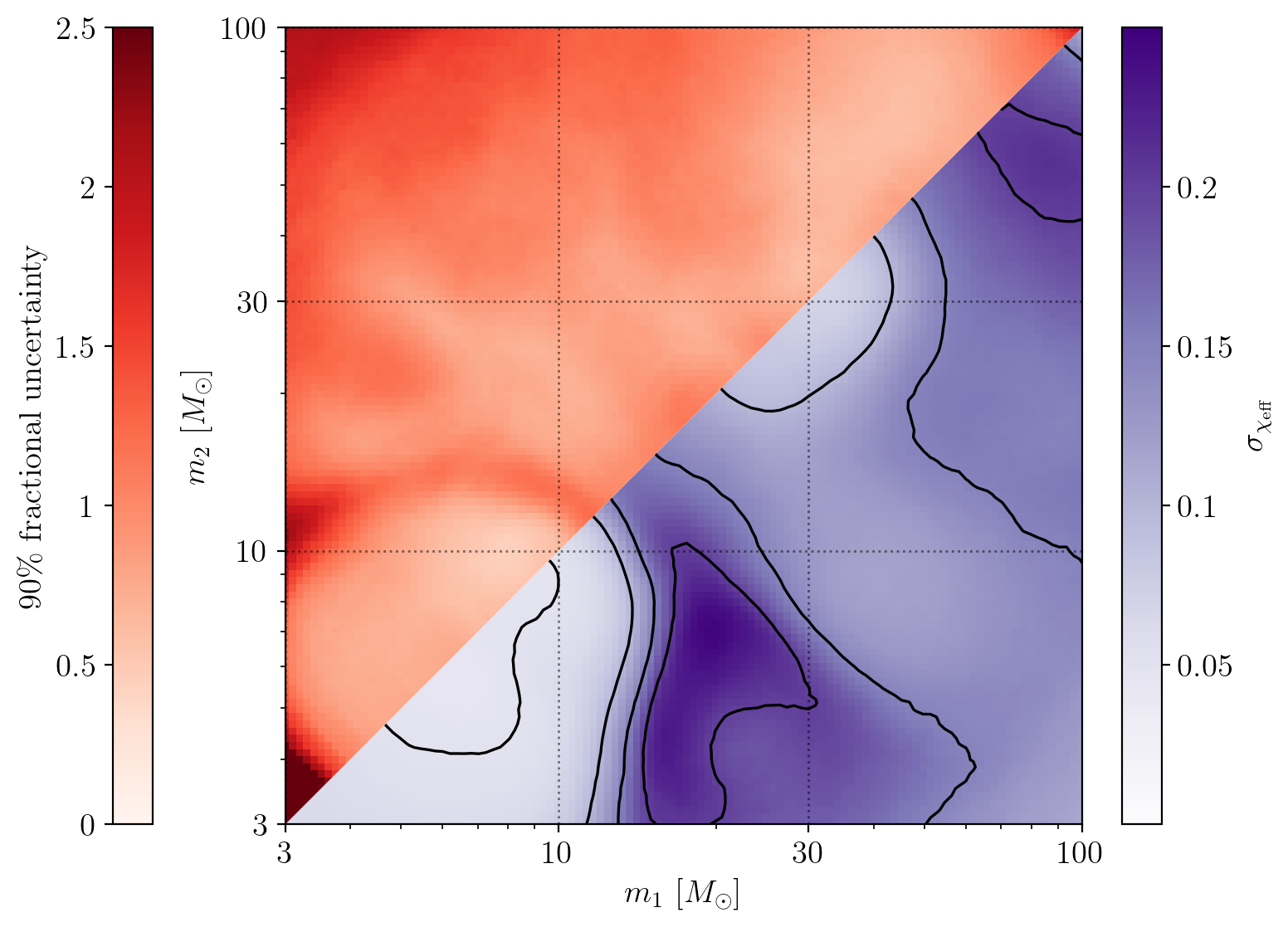}
    \caption{Fraction of negative \cheff (top) and standard deviation (bottom) of \cheff
    across the $(m_1, m_2)$ plane.}
    \label{fig:chieff_stat_2d}
\end{figure}
Finally, we attempt to localize features of interest in the spin distributions in still more detail by showing the same summary quantities over the $(m_1, m_2)$ plane in Figure~\ref{fig:chieff_stat_2d}.  The negative-\cheff fraction is only measured with small and reliable uncertainty in small regions of the plane: close to the $10\,\msun$ peak where it is $\leq 0.2$, and in the $30$--$50\,\msun$ range where it is near $0.5$.  (Recall that bootstrap uncertainties can be unreliable in regions with sparse detections, in particular for mass ratios $\sim\!0.3$ or lower given current data.) 
For the $(m_1, m_2) \simeq (30, 10)\,\msun$ branch the negative fraction is also close to $0.5$, but with high uncertainty due to small event count. 

The \cheff population standard deviation is less dominated by uncertainties, showing an alternation of higher and lower values similar to the 1D trends.  The fact that low $\sigma_{\cheff}$ values are only supported close to the equal-mass line is consistent with the reported negative correlation of $q$ with the width of the spin distribution~\cite{LIGOScientific:2026ctl}. 

While these results support the general picture of transitions in spin properties over component mass~(compare~\cite{Mould:2022ccw,Pierra:2024fbl,Antonini:2025zzw,Tong:2025xir,LIGOScientific:2026ctl,Rinaldi:2026nyb,Flanagan:2026ayy,Flanagan:2026btu}), we do not find unambiguous signatures of separation between ``first-generation'' mergers with small and/or orbit-aligned component spins vs.\ ``second-generation'' with large and isotropically oriented spins: in most cases we find more gradual changes in properties.   
We are still limited by small number statistics in relevant parts of parameter space and large measurement uncertainties for high-mass BBH.  If relatively sharp transitions exist, significantly higher detection counts may be required to reconstruct them clearly.

\section{Results: the gazetteer}
\label{sec:pop_PE}

As mentioned in Sec.~\ref{ss:pe_sampling}, for each BBH merger we select a population-reweighted parameter sample at each iteration.  Therefore, the collection of such samples over many iterations provides a \emph{population-informed} estimate of the event's properties.  If the population distribution is more precisely determined as compared to the uninformative PE prior, such estimates are more accurate and, in most cases, more precise than the PE posteriors~\cite{Hogg:2010ma,Fishbach:2019ckx,Galaudage:2019jdx,Mould:2026nle}.  Schematically, if the population is ``peaked'' (concave) over the region of parameter space where an event is supported, the reweighted estimate will be more precise; conversely if the population has a ``valley'' or ``gap'' over the corresponding region, the estimate may be less precise, i.e., the event's properties may be more uncertain. 

As by definition more events are close to population peaks than to gaps or valleys, uncertainties shrink in the majority of cases.  Parameter uncertainties grow under reweighting for events which are ``between peaks'', where it is uncertain which of two or more apparent subpopulations the event belongs to. 

The population-weighted masses and aligned spin also, in general, shift to higher or lower values than the original PE, due to the \emph{gradients} of the population distribution (or in the \cheff case, due to its dependence differing from the PE prior). 

Other parametric or non-parametric population analyses are, of course, also capable of producing ``population-weighted'' parameter estimates, but the continuous and smoothly-varying nature of the KDE reconstruction and its ability to follow multi-dimensional population features constitute advantages.  As discussed above, measurement errors are often correlated between different parameters.  While a ``binned'' 
non-parametric model also allows for 3- or higher-dimensional population structure, individual event properties could be nontrivially biased by the piecewise-constant nature of the model, depending on the size and placement of bins. 
\begin{figure}[tbp]
    \centering
    \includegraphics[width=0.9\columnwidth,trim={0 0 0 15},clip]{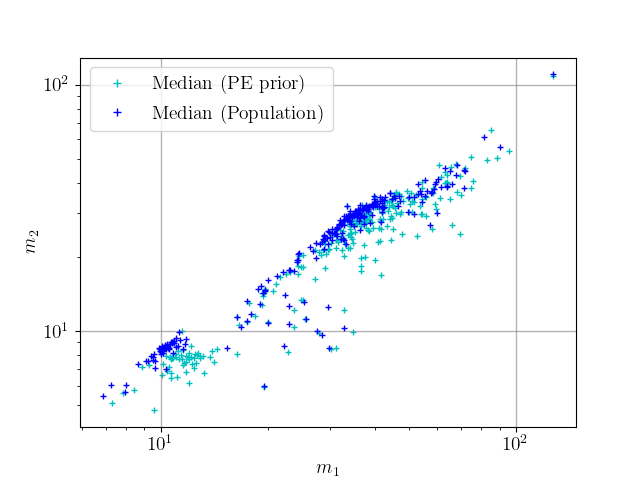}
    \caption{Comparison of median primary and secondary BH masses using the default PE prior vs.\ the reconstructed population prior.}
    \label{fig:m1m2_medians}
\end{figure}
In Fig.~\ref{fig:m1m2_medians} we illustrate trends in the population-weighted mass estimates, as against uninformed PE.  While binaries near the 10\,\msun\ and 35\,\msun\ overdensities have significantly more equal estimated masses with the population analysis, the branch with $m_1 \sim 15\text{--}35\,\msun,\ m_2 \sim 10\,\msun$ (nicknamed \emph{horizontal} in \cite{Guttman:2026cnv}) has almost unchanged masses, reflecting its more diffuse distribution. 
\begin{figure}[tbp]
    \centering
    \includegraphics[width=0.9\columnwidth,trim={0 0 0 15},clip]{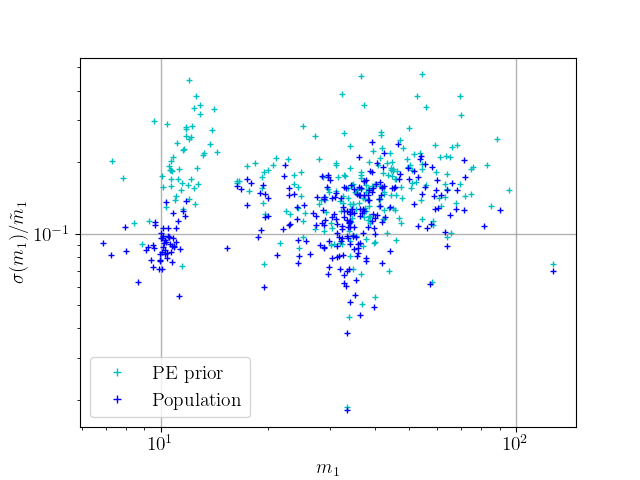}
    \includegraphics[width=0.9\columnwidth,trim={0 0 0 15},clip]{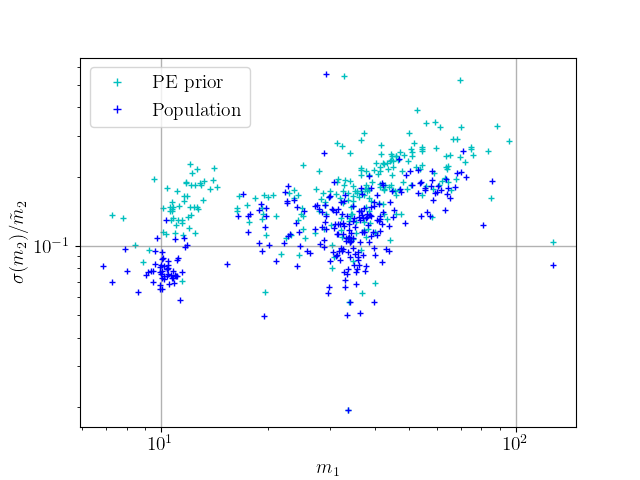}
    \caption{Comparison of measurement accuracy for primary (top) and secondary (bottom) BH masses between default PE and population priors.}
    \label{fig:m1_m1m2stds}
\end{figure}

Fig.~\ref{fig:m1_m1m2stds} shows changes in parameter precision (standard deviation over samples, normalized to the median) for the population analysis as against original PE.  The majority of events show significant improvements in precision, particularly in the low-mass regime where the large PE uncertainty was mainly driven by degeneracy with errors in \cheff, given the uninformed priors~\cite{Baird:2012cu}. 

\begin{figure}[tbp]
    \centering
    \includegraphics[width=0.9\columnwidth,trim={0 0 0 15},clip]{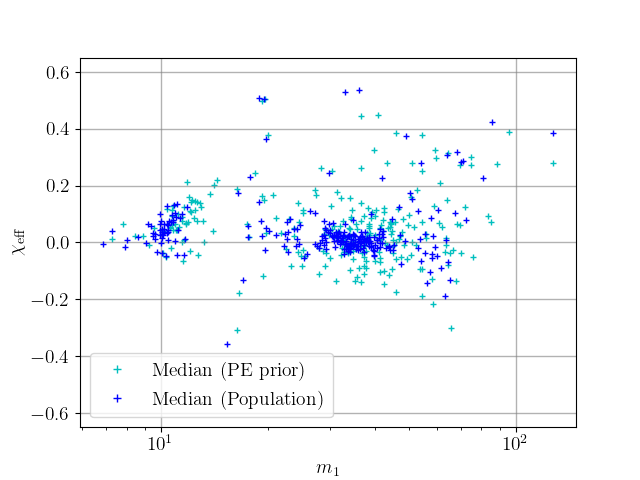}
    \includegraphics[width=0.9\columnwidth,trim={0 0 0 15},clip]{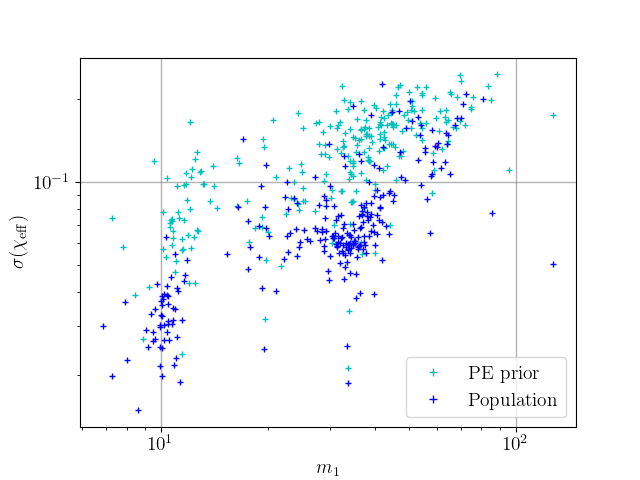}
    \caption{Comparisons of effective spin median values (top) and measurement accuracy (bottom), as a function of primary mass.}
    \label{fig:m1_chieffstats}
\end{figure}
Shifts in the estimated \cheff and changes in its measurement accuracy due to the population reweighting are shown in Fig.~\ref{fig:m1_chieffstats}.  Here, many events have \cheff clustering tightly around 0 or small positive values, and see substantial reductions in uncertainty; conversely a small number of events for $m_1$ in the $(15\text{--}20)\,\msun$ range and above the $35\,\msun$ feature show an increase in spin uncertainty.  This occurs when $|\cheff|$ is relatively large ($\gtrsim\!0.4$) thus the event lies outside the main population, or in one case for GW230723\_101834 with $m_1 \simeq 17\,\msun$, $\cheff \simeq -0.2$, also a sparsely populated region. 

\begin{figure}[tbp]
    \centering
    \includegraphics[width=0.95\columnwidth]{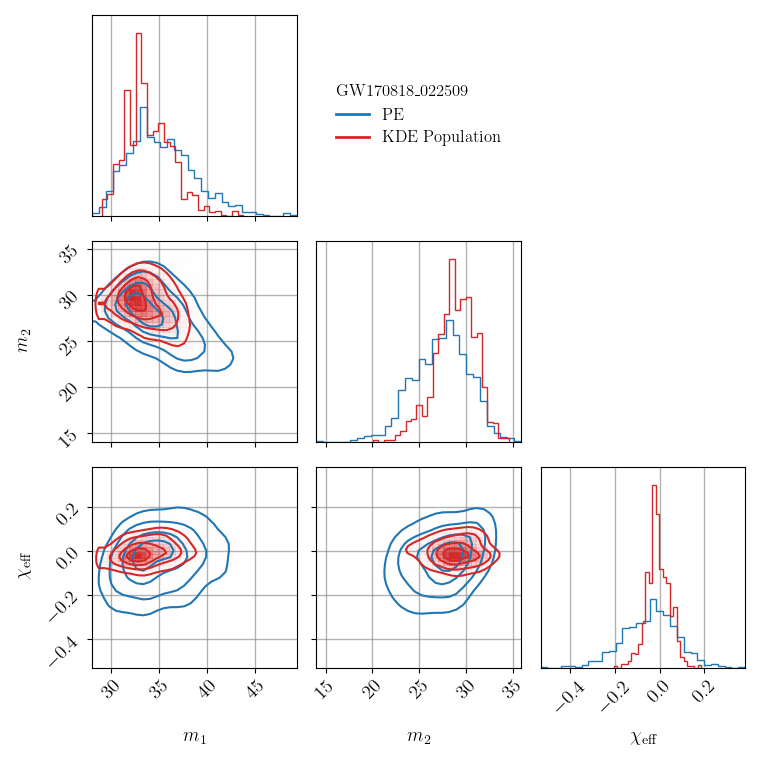}
    \caption{Comparison of estimated properties between the uninformed PE prior and population reweighting, for the BBH merger GW170818.  (2d posterior density estimates are smoothed for clarity of presentation.)}
    \label{fig:170818_PE}
\end{figure}
\begin{figure}[tbp]
    \centering
    \includegraphics[width=0.95\columnwidth]{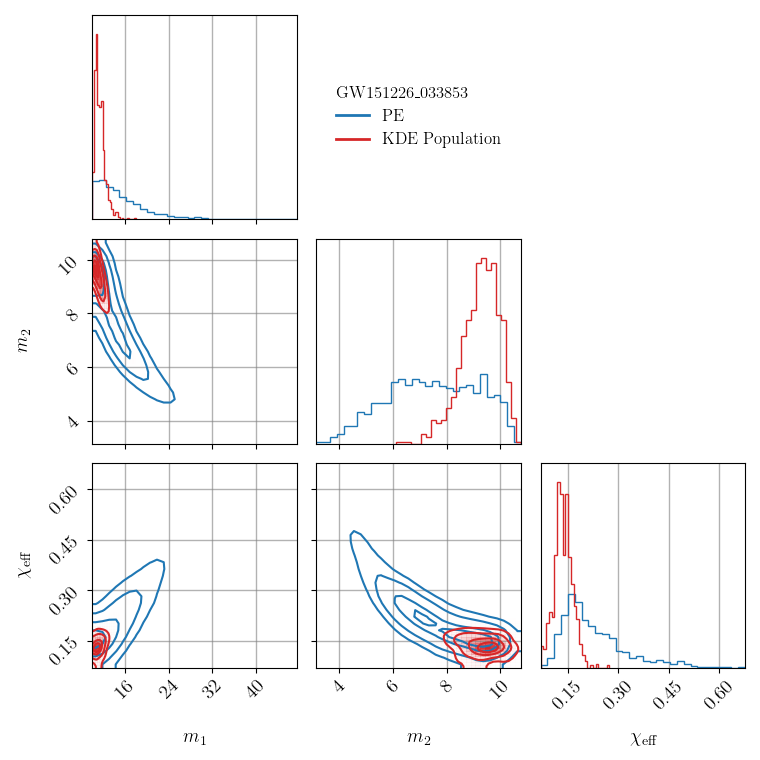}
    \caption{Comparison of estimated properties between the uninformed PE prior and population reweighting, for the BBH merger GW151226.}
    \label{fig:151226_PE}
\end{figure}
\begin{figure}[tbp]
    \centering
    \includegraphics[width=0.95\columnwidth]{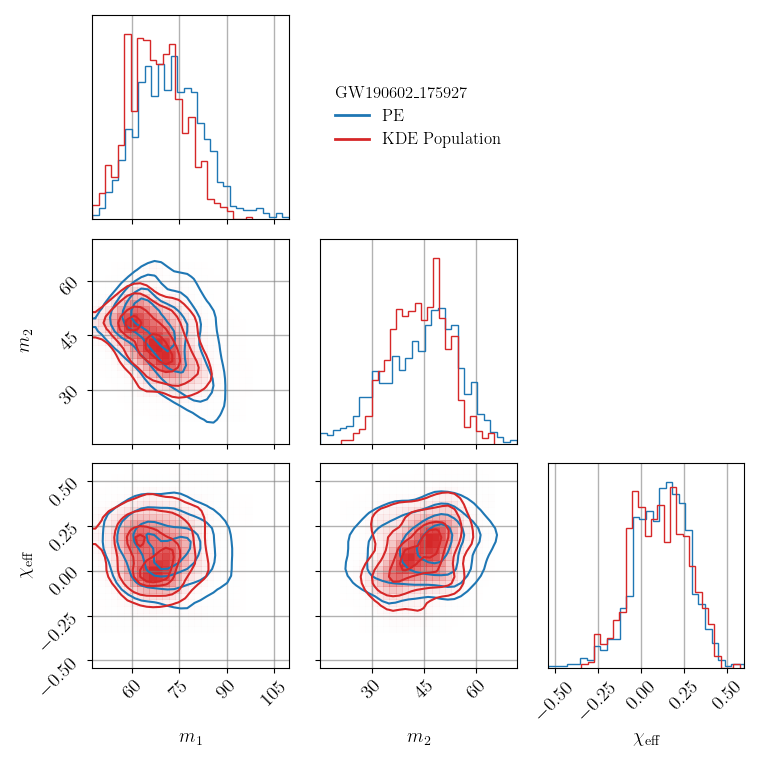}
    \caption{Comparison of estimated properties between the uninformed PE prior and population reweighting, for the BBH merger {GW190602\_175927}.}
    \label{fig:190602_PE}
\end{figure}

We illustrate the effect of population reweighting on a few representative events in Figs.~\ref{fig:170818_PE}--\ref{fig:190602_PE}. 
In general, low-mass BBH around the $10\,\msun$ feature are subject to most change in their estimated properties, since first, one combination of component masses and \cheff is almost unconstrained by the data in PE analysis, due to degeneracies in the GW signal; and second, the astrophysical population peak is well defined and narrow over all three dimensions. 

Conversely, events whose properties are outliers or isolated with respect to the detected catalog, i.e.\ in regions with a low density of candidates, see their properties almost unchanged by the population analysis: due to the adaptive design of the KDE, the estimated rate will be slowly-varying over such regions, and hence result in a small or negligible shift relative to the PE prior.  In the limit of a small number of detected events, the KDE reverts to a ``KKL''-like method where the population is assumed to be supported only at the candidates' parameter values \cite{Kim:2002uw}.

\section{Discussion}
\label{sec:discussion}

With the rapidly growing catalog of BBH observations, while the population distribution now clearly exhibits several nontrivial features deviating from simple power-law or Gaussian models, such features still lack an unambiguous connection with realistic models of compact binary formation and evolution.  A rich and bewildering variety of phenomenological population models have been deployed, in the hope of bridging this gap by capturing some specific observable properties of the actual population in one or more channels.  However, inferences from such models rely on the true population being sufficiently similar to the assumed functional form of the model; in practice, it is difficult to diagnose the extent and impact of deviations from such assumptions. 

Here, we pursue a parallel alternative track of global, fully data-driven exploratory analysis, aimed at reconstructing the population over a subset of informative and astrophysically relevant parameters; our adaptive KDE-based method is conceptually straightforward, and allows for an intuitive control of bias and variance for the resulting estimated rate distribution. 
In particular, as we choose kernels with diagonal covariance, the KDE cannot impose artificial correlations between component masses and spin; nor does the method enforce a specific number or shape of subpopulations. 
The price of this flexibility is that uncertainties are largest, and least reliably estimated, in sparsely populated regions of the 3D parameter space.  Such uncertainties tend to be dominant in unequal-mass regions ($q\lesssim 0.3$). 

In this context, we summarize possible astrophysical interpretations of the population structure uncovered by our analysis and compare them with other GWTC-5 analyses. We note where they agree or disagree and where our results yield additional insights, and we point out which conclusions remain uncertain. 

We begin at low masses. Stellar-structure models predict that the pre-collapse core compactness of binary-stripped stars varies non-monotonically with core mass, so that BH masses cluster near $\sim\!9$ and $\sim\!16\,M_\odot$ with a dearth in between~\cite{Schneider:2023mxe}; in chirp mass this appears as a gap at $\mathcal{M}\approx10$--$12\,M_\odot$~\cite{Schneider:2023mxe, Galaudage:2024meo}. Our reconstruction does show a minimum along the equal-mass line at $m_1=m_2=12.8^{+7.8}_{-0.8}\,M_\odot$, where the rate density falls by a factor of $\sim\!100$ relative to the $9\,M_\odot$ peak (Sec.~\ref{sec:results}), and a depletion at similar masses is also reported by~\cite{Guttman:2026cnv}. However, the significance of such a dip is still debated~\cite{Adamcewicz:2024jkr}; we find it to be a true 2D minimum, rather than a saddle between the two peaks, in only $70\%$ of iterations.
As noted in Sec.~\ref{sec:results}, the full 2D structure does not quantitatively support the compactness-peak interpretation.
Our reconstruction instead shows an unequal-mass branch extending to mass ratio $\sim\!3:1$, i.e.\ $(m_1,m_2)\simeq(30,9)\,M_\odot$ (Fig.~\ref{fig:m1m2-2D-rate-unc}), also identified as a ``horizontal'' branch by~\cite{Guttman:2026cnv}. 
This branch consists precisely of binaries that straddle a component mass gap, and thus populate a putative gap in chirp mass.  Possible explanations include that 
the isolated-binary channel sometimes produces cross-gap pairs, for example via stable mass transfer with mass-ratio reversal~\cite{Chen:2026kyj,Broekgaarden:2022nst};
or that the branch forms in a different channel, for instance dynamical pairing of $\sim\!9\,M_\odot$ BHs with heavier primaries. 
While the spin distribution could in principle discriminate between these cases,
with current data our spin estimates have too high uncertainties at mass ratios $q\lesssim 0.3$ (e.g.\ Fig.~\ref{fig:chieff_stat_2d}) due to a scarcity of detections.

Above the $35\,M_\odot$ feature, the preferred secondary mass is nearly independent of $m_1$, lying at $30$--$35\,M_\odot$ at the upper end of the equal-mass population, with a weaker preference for $\sim\!9\,M_\odot$ secondaries (Fig.~\ref{fig:secondary-mass-at-m1}). Features of approximately constant $m_2$ are a generic signature of dynamical pairing, in which companions are drawn from a common BH mass spectrum so that its peaks persist as fixed-$m_2$ features~\cite{Fishbach:2019bbm, Farah:2023swu, Antonini:2026yzo}. If, in addition, the high-mass primaries are largely merger remnants, as suggested by analyses of the pair-instability gap~\cite{Tong:2025wpz}, then the $35\,M_\odot$ feature and the high-mass tail are not independent: the former supplies the secondaries of the latter. Several GWTC-5 analyses find a broad, high-spin and approximately isotropic component above $\sim\!45$--$60\,M_\odot$, consistent with this reading~\cite{LIGOScientific:2026ctl, Flanagan:2026ayy, Hussain:2026mxk, Guttman:2026cnv}. This interpretation is not unique, however: binary evolution can produce a similar mass structure~\cite{Olejak:2026nhy}, and our own spin results do not show a regime clearly dominated by hierarchical mergers (Sec.~\ref{sec:results}).

Analyses disagree on whether the high-mass \cheff distribution is symmetric. Rinaldi et al.~\cite{Rinaldi:2026nyb} find an aligned subpopulation above $\sim\!50\,M_\odot$ centered at $\cheff\simeq0.47$, and suggest that it may originate in AGN disks rather than isotropic clusters. Alvarez-L\'opez et al.~\cite{Alvarez-Lopez:2026ymo} instead find support for an anti-aligned contribution at $m_1\approx46$--$65\,M_\odot$; GW191109, an event affected by a data-quality issue, contributes most strongly to it, although the anti-aligned component remains preferred when this event is excluded. Our reconstruction lies between these pictures. Above $\sim\!50\,M_\odot$ the \cheff distribution broadens significantly and a positive excess is supported by several events, but we find no support for $\cheff <-0.3$, and the apparent dominance of positive \cheff at the highest masses rests on only one or two events (Sec.~\ref{sec:results}). Conditional spin properties in this sparsely populated region are also where our bootstrap is most likely to underestimate uncertainties (Sec.~\ref{ss:bias_variance}). We therefore regard the symmetry of the high-mass \cheff distribution as unresolved.

For the global \cheff distribution, the LVK finds it to be asymmetric with at least $9\%$ of mergers arising in channels with some preference for spin--orbit alignment, based on bivariate skewed and PixelPop models~\cite{Banagiri:2025dxo,LIGOScientific:2026ctl}. Our reconstruction, like those of~\cite{Alvarez-Lopez:2026ymo,Mould:2026hfh}, instead suggests a nearly symmetric, near-Gaussian bulk plus a positive excess extending from $\cheff\sim0.2$ up to $\sim\!0.5$ (Fig.~\ref{fig:cheff-1Drate}). 
In our reconstruction the bulk is centered at slightly positive \cheff, but this offset is driven by the $\sim\!10\,M_\odot$ peak, which dominates the merger rate and within which the mean \cheff rises with $m_1$; around the $32\,M_\odot$ peak the bulk is nearly symmetric about zero. The positive excess, by contrast, is supported over a range of masses including the $30$--$40\,M_\odot$ region (Sec.~\ref{sec:results}).

The excess extends to $\cheff \sim0.5$, comparable to the maximum $|\cheff|\simeq 0.47$ expected for hierarchical mergers with small natal spins, isotropic orientations and $q\simeq0.5$~\cite{Antonini:2025zzw}. Since this bound depends on the mass ratio and on the natal spins of first-generation BHs, the maximum \cheff alone does not demand an additional channel. The stronger argument is the asymmetry: isotropic hierarchical mergers populate positive and negative \cheff equally, whereas we find only a much weaker negative excess, and no support for $\chi_\mathrm{eff}<-0.3$ at high mass. This suggests a contribution from an aligned channel, such as tidal spin-up in close isolated binaries, chemically homogeneous evolution or AGN disks, in addition to cluster dynamics, although the evidence rests on relatively few events. At lower mass, a subpopulation of spinning second-generation BHs with primary masses $\sim\!13$--$18\,M_\odot$, containing GW241011 and GW241110, has been proposed as a signature of dense, metal-rich star clusters~\cite{LIGOScientific:2025brd,Tong:2025xir}; such a population contributes at both positive and negative \cheff, consistent with both the excess near $m_1\sim20\,M_\odot$ and the negative-\cheff island due to GW241110 in our reconstruction. Distinguishing various proposed channels will require higher statistics, and possibly also in-plane spin information via $\chi_\mathrm{p}$~\cite{Mould:2022ccw,Wang:2025nhf, Plunkett:2026pxt,Ray:2026qer} (or the total spin vector, see~\cite{Gibson:2026jwa}), which our current analysis does not include.

While earlier catalogs suggested that mean \cheff is anticorrelated with $q$~\cite{Callister:2021fpo}, such correlations are sensitive to model assumptions~\cite{Heinzel:2023hlb}.  In GWTC-5 the LVK instead finds evidence for a broadening of \cheff at low $q$, which could arise either from a single $q$-dependent channel or from a mix of channels~\cite{LIGOScientific:2026ctl}. Our results favour the latter, as low-$q$ systems lie mainly in the cross-gap (i.e.\ $30,10\,\msun$) branch and at high mass 
(Sec.~\ref{sec:results}), and above $\sim\!50\,M_\odot$ the \cheff distribution is significantly broader than in the $10\,M_\odot$ peak. A model that correlates the width of \cheff  with $q$ would then actually be measuring %
a superposition of subpopulations with different mass ratios and spins. A similar caution applies to the reported broadening of \cheff with redshift~\cite{Biscoveanu:2022qac,Heinzel:2023hlb,LIGOScientific:2026ctl}: heavier binaries are detected to larger distances, so a mass-localized broad component can mimic redshift evolution unless mass, spin and redshift are modelled jointly. Testing this explicitly would require extending our reconstruction to include redshift dependence.

Returning to the $\sim\!10\,M_\odot$ peak which dominates the global merger rate, several GWTC-5 analyses agree with \cite{Godfrey:2023oxb} that BBHs below $\sim\!15$--$20\,M_\odot$ have small, preferentially aligned spins, distinct from the rest of the population~\cite{Flanagan:2026btu, Hussain:2026mxk, Rinaldi:2026nyb, Guttman:2026cnv}, as in our reconstruction where around $10\,M_\odot$ the negative-\cheff fraction is only $\sim\!0.2$ (Sec.~\ref{subsec:results_spin}). The analyses differ on the form of the change with mass. A parametric transition model places a fairly sharp switch at $m_1\simeq15\,M_\odot$~\cite{Flanagan:2026btu}, whereas we 
find a gradual rise of mean \cheff with $m_1$, from a value consistent with zero at $7\,M_\odot$ to $\sim\!0.05$ at $13\,M_\odot$. 
In transition regions with a relatively low density of events, any rapid variation in properties cannot \emph{even in principle} be measured precisely.  Our reconstruction builds in such constraints from limited information via the adaptive kernel width, which effectively enforces a smooth trend over regions with sparse detections. 
 
The more interesting astrophysical question is why spins in the peak are positive yet small and have non-negligible support at $\chi_\mathrm{eff}<0$. Tidal spin-up 
in close isolated binaries may naturally yield small positive \cheff (e.g.~\cite{Qin:2018vaa,Kapil:2026hyn,Ma:2026tah}), and a rise with mass is plausible if the spin-up efficiency or core mass increases along the peak. The negative tail is harder to explain: depending on model assumptions, the standard isolated-binary channel can produce some negative \cheff~\cite{Baibhav:2024rkn,Dossena:2026cwf}, but reproducing the inferred fraction may require natal kicks of $\gtrsim100\,\mathrm{km\,s^{-1}}$ for low-mass BHs, or a contribution from hierarchical triples~\cite{Stegmann:2025zkb,Flanagan:2026btu,Stegmann:2026rvs}. 
Spin tilts (if modelled with sufficient flexibility~\cite{Wolfe:2026meb}) or in-plane spin information may help in diagnosing formation in the low-mass peak, motivating extension of our current analysis method. 

Several issues need attention before these features can be considered established. First, some of the spin features discussed above rest on very few events. GW241011, GW241113 and possibly GW231118\_005626 drive the excess at $(m_1,\chi_\mathrm{eff})\approx(20\,M_\odot,0.5)$; GW241110 alone produces the negative-\cheff island at lower mass; and the apparent dominance of positive \cheff at the highest masses rests on one or two events (Sec.~\ref{sec:results}). Conversely, the anti-aligned high-mass contribution found by~\cite{Alvarez-Lopez:2026ymo} draws most strongly on GW191109, whose \cheff estimate is affected by a data-quality issue, and which our reconstruction does not reproduce as support at $\chi_\mathrm{eff}<-0.3$. Reconstructions that omit one event at a time would show which features are robust; we leave these to future work. Second, these sparse regions are also where our bootstrap uncertainties on conditional spin properties are least reliable (Sec.~\ref{ss:bias_variance}). 
Third, because we reconstruct only \cheff, our inference that spins outside the $10\,M_\odot$ peak are consistent with isotropic orientations rests on the negative-\cheff fraction being consistent with $0.5$; it is therefore indirect, and cannot be compared one-to-one with analyses that infer tilt distributions~\cite{Hussain:2026mxk, LIGOScientific:2026ctl}. 

Taken together, the GWTC-5 data increasingly point to a set of
mass-localized subpopulations with distinct pairing and spin properties, rather than a single population with smooth correlations. In this picture
the most decisive near-term tests are three questions. The first is the spin distribution of the unequal-mass ``horizontal'' branch, which bears directly on the pairing assumption behind compactness-peak predictions. 
The second is the symmetry of the \cheff distribution in the high-mass tail, which distinguishes isotropic clusters from aligned environments. The third is whether apparent \cheff evolution with $q$ and $z$ survives joint modelling with mass.

To support further exploration of the 3D BBH ``landscape'' for such questions, as well as more general astrophysical investigation, we release the products of our analysis\footnote{\url{https://zenodo.org/records/25249490}}:
the KDE hyperparameters (kernel locations, weights and per-event bandwidths) for each iteration; the 2D rate densities evaluated in the $(m_1,m_2)$, $(m_1,\chi_\mathrm{eff})$ and $(m_2,\chi_\mathrm{eff})$ planes; and, for each BBH event, the population-reweighted parameter samples of Sec.~\ref{sec:pop_PE}, which provide population-informed single-event estimates for follow-up studies. The adaptive KDE base library is available at \url{https://github.com/tdent/pop-de}, and the iterative reweighting analysis, post-processing and plotting codes at \url{https://github.com/jam-sadiq/MultidimensionalIterativeKDE}.

While this work was in internal review, we became aware of other recent studies of the BBH mass and spin population~\cite{Alvarez-Lopez:2026aiw,Callister:2026llp,Heinzel:2026bqm} which in some cases indicate similar detailed structures consistent with our findings. 

\acknowledgments
TD, ALM and JCB acknowledge support from grant PID2024-160643NB-I00 of the Ministerio de Ciencia, Innovaci{\'o}n y Universidades and Agencia Estatal de Investigaci{\' o}n, from Mar{\' i}a de Maeztu grant CEX2023-001318-M funded by MICIU/AEI/10.13039/501100011033, and from Grant ED431F 2025/04 of the Galician Conselleria de Educacion, Ciencia, Universidades e Formacion Profesional. JCB is also supported by the Ramon y Cajal Fellowship RYC2022-036203-I and by the European Horizon Europe staff exchange (SE) programme HORIZON-MSCA2021-SE-01 Grant No. NewFunFiCO-101086251.
JS and AL acknowledge support from the Institut de Fisica d'Altes Energies (IFAE) which has been accredited as Centro de Excelencia Severo Ochoa by the Spanish State Research Agency for the period 2025 - 2028.

The authors are grateful for computational resources provided by the LIGO Laboratory and supported by National Science Foundation Grants PHY-0757058 and PHY-0823459. This research has made use of data or software obtained from the Gravitational Wave Open Science Center (gwosc.org), a service of the LIGO Scientific Collaboration, the Virgo Collaboration, and KAGRA. This material is based upon work supported by NSF's LIGO Laboratory which is a major facility fully funded by the National Science Foundation, as well as the Science and Technology Facilities Council (STFC) of the United Kingdom, the Max-Planck-Society (MPS), and the State of Niedersachsen/Germany for support of the construction of Advanced LIGO and construction and operation of the GEO600 detector. Additional support for Advanced LIGO was provided by the Australian Research Council. Virgo is funded, through the European Gravitational Observatory (EGO), by the French Centre National de Recherche Scientifique (CNRS), the Italian Istituto Nazionale di Fisica Nucleare (INFN) and the Dutch Nikhef, with contributions by institutions from Belgium, Germany, Greece, Hungary, Ireland, Japan, Monaco, Poland, Portugal, Spain. KAGRA is supported by Ministry of Education, Culture, Sports, Science and Technology (MEXT), Japan Society for the Promotion of Science (JSPS) in Japan; National Research Foundation (NRF) and Ministry of Science and ICT (MSIT) in Korea; Academia Sinica (AS) and National Science and Technology Council (NSTC) in Taiwan.

\bibliography{reference}
\newpage

\appendix
\section{Analytic marginalization of the effective spin from a 3D KDE}
\label{app:analytic}

In this section, we describe how the summary statistics of the effective spin
\cheff at fixed component masses, the marginal density, the
conditional mean, the conditional standard deviation, and the fraction of support at \cheff $<0$, are obtained \emph{analytically} from a
three-dimensional kernel density estimate (KDE) over
$(m_1,m_2,\cheff)$. The advantage of our approach is that none of these quantities
requires evaluating the KDE on a dense \cheff grid and integrating
numerically. Each reduces to a \emph{reweighting} of the same
two-dimensional $(m_1,m_2)$ kernels, so the cost is a small number of 2D KDE evaluations rather than a full 3D grid evaluation followed by
quadrature. This is the source of the speed-up for our density estimates.

\subsection{Separability of the effective-spin kernel}

The adaptive KDE places, at each sample $i$, a product Gaussian kernel
in the internal (transformed, standardized, rescaled) coordinates, with
a single per-sample bandwidth $h_i$. Because \cheff is treated with a
linear (\texttt{'none'}) transform, its kernel factor separates cleanly
from the $(m_1,m_2)$ factors, and the estimated density in the physical
coordinates can be written
\begin{equation}
\begin{aligned}
  p(m_1,m_2,\cheff)
  &= \frac{1}{W}\sum_{i} w_i\, \mathcal{K}_i(m_1,m_2)\,
     \mathcal{N}\!\left(\cheff;\,\chi_i,\,\sigma_i\right), \\
  W &= \sum_i w_i .
\end{aligned}
\label{eq:sep}
\end{equation}
where $w_i$ are the per-sample weights, $\mathcal{K}_i(m_1,m_2)$ is the
$(m_1,m_2)$ part of sample $i$'s kernel (carrying all the corresponding
Jacobian factors), $\chi_i$ is the \cheff value of sample $i$, and
$\mathcal{N}(\cdot;\mu,\sigma)$ is a normalized 1D Gaussian. The
physical width of the \cheff kernel follows from the transform chain:
in the internal coordinate $w=\cheff\, r_\chi/s_\chi$ each kernel has
width $h_i$, so mapping back to physical \cheff gives
\begin{equation}
  \sigma_i = h_i\,\frac{s_\chi}{r_\chi},
  \label{eq:sigma}
\end{equation}
with $r_\chi$ the rescale factor of the \cheff dimension and $s_\chi$ the standard deviation of the \cheff samples used in
standardization. (In the code $r_\chi=1/\mathrm{bwz}$ and
$s_\chi=\texttt{np.std(marg\_values)}$.)

The consequence of Eq.~\eqref{eq:sep} is that \emph{any} integral of a
function $f(\cheff)$ against $p$ leaves the $(m_1,m_2)$ kernels
untouched and only reweights each sample by a scalar,
\begin{equation}
\begin{aligned}
  &\int f(\cheff)\, p(m_1,m_2,\cheff)\, \dd\cheff \\
  &\qquad = \frac{1}{W}\sum_i w_i\, a_i(f)\, \mathcal{K}_i(m_1,m_2), \\
  &a_i(f) \equiv \int f(\cheff)\,
     \mathcal{N}(\cheff;\chi_i,\sigma_i)\,\dd\cheff .
\end{aligned}
\label{eq:master}
\end{equation}
Equation~\eqref{eq:master} is the ``kernel trick'' exploited
throughout: a marginal integral over \cheff becomes a
\emph{single} 2D KDE built on the projected samples $(m_1,m_2)$ with
modified weights $w_i\,a_i(f)$. We define the reweighted 2D field
\begin{equation}
  S[a](m_1,m_2) \;\equiv\;
  \frac{1}{W}\sum_i w_i\, a_i\, \mathcal{K}_i(m_1,m_2),
  \label{eq:S}
\end{equation}
computed in practice by training a 2D KDE with weights $w_i a_i$ and
undoing the estimator's internal weight normalization by the factor
$\left(\sum_i w_i a_i\right)/W$.

\subsection{Analytical Estimates}

Choosing $f$ gives each summary statistic in closed form. For the marginalized density we can use that if $f=1$, $a_i=\int\mathcal{N}\,\dd \cheff=1$ and
\begin{equation}
  \rho_0(m_1,m_2)\equiv\int p\,\dd \cheff = S[1],
  \label{eq:rho0}
\end{equation}
i.e.\ the ordinary 2D marginal KDE. The
projection of the 3D KDE onto $(m_1,m_2)$ is therefore obtained
directly, with no \cheff quadrature.

\textbf{Conditional mean.}

For $f=\cheff$, the first moment of a Gaussian gives the
width-independent factor $a_i=\chi_i$, so
\begin{equation}
  \rho_1(m_1,m_2)\equiv\int \cheff\,p\,\dd\cheff = S[\chi_i],
    \label{eq:rho1}
\end{equation}

\begin{equation}
  \langle\cheff\mid m_1,m_2\rangle = \frac{\rho_1}{\rho_0}.
  \label{eq:mean}
\end{equation}
Note the mean needs only the sample values
$\chi_i$, not the widths $\sigma_i$.

\textbf{Conditional standard deviation.}
\\
For $f=\cheff^2$, the second raw moment of a Gaussian is
$a_i=\chi_i^2+\sigma_i^2$, hence
\begin{equation}
  \rho_2(m_1,m_2)\equiv\int \cheff^2\,p\,\dd\cheff
  = S\!\left[\chi_i^2+\sigma_i^2\right],
  \label{eq:rho2}
\end{equation}
and the conditional variance and standard deviation follow from the
raw moments,
\begin{equation}
  \mathrm{Var}(\cheff \mid m_1,m_2)
  = \frac{\rho_2}{\rho_0}-\left(\frac{\rho_1}{\rho_0}\right)^2,
\end{equation}

and 
\begin{equation}
  \sigma_{\cheff} = \sqrt{\mathrm{Var}}.
  \label{eq:std}
\end{equation}
Here $\rho_2$  is the marginalized standard deviation over \cheff. The $\sigma_i^2$ term is the intrinsic
broadening of each kernel: it must be retained, since dropping it would
bias the width low. Because $\rho_2$ depends on $\sigma_i$ through
Eq.~\eqref{eq:sigma}, the standard deviation (like the negative
fraction below) requires the per-sample bandwidths $h_i$.

\paragraph{Negative fraction.}
For the indicator $f=\mathbf{1}_{[\chi_{\rm lo},\,\chi_{\rm thr}]}$, the
Gaussian integral over a finite interval is a difference of
standard-normal CDFs, $a_i=\Phi\!\big((\chi_{\rm thr}-\chi_i)/\sigma_i\big)
-\Phi\!\big((\chi_{\rm lo}-\chi_i)/\sigma_i\big)$. Writing the numerator
over $[\chi_{\rm lo},0]$ and the denominator over the physical support
$[\chi_{\rm lo},\chi_{\rm hi}]$, we get
\begin{equation}
  P(\cheff<0\mid m_1,m_2)
  = \frac{\displaystyle\int_{\chi_{\rm lo}}^{0} p\,\dd\cheff}
         {\displaystyle\int_{\chi_{\rm lo}}^{\chi_{\rm hi}} p\,\dd\cheff}
  = \frac{S[a_i^{\rm neg}]}{S[a_i^{\rm trunc}]}.
  \label{eq:negfrac}
\end{equation}
Note that we truncate the denominator to $[\chi_{\rm lo},\chi_{\rm hi}]$ to guarantee a physical
fraction in $[0,1]$.

\end{document}